\documentclass[aps,reprint,amsmath,amssymb,superscriptaddress]{revtex4-2}

\usepackage[english]{babel}
\usepackage{graphicx}
\usepackage{comment}
\usepackage{mathtools}
\usepackage{physics}
\usepackage{siunitx}
\usepackage{float}
\usepackage{algorithm}
\usepackage{algpseudocode}
\usepackage{xspace,xparse}
\usepackage{xcolor}
\usepackage{multirow}
\usepackage{booktabs}
\usepackage{xr-hyper}
\usepackage{hyperref}
\usepackage{cleveref}	%
\mathtoolsset{showonlyrefs}
\NewCommandCopy{\origcref}{\cref}
\NewCommandCopy{\origCref}{\Cref}
\NewCommandCopy{\origlabelcref}{\labelcref}
\RenewDocumentCommand{\cref}{s m}{\noeqref{#2}\IfBooleanTF{#1}{\origcref*{#2}}{\origcref{#2}}}
\RenewDocumentCommand{\Cref}{s m}{\noeqref{#2}\IfBooleanTF{#1}{\origCref*{#2}}{\origCref{#2}}}
\RenewDocumentCommand{\labelcref}{m}{\noeqref{#1}\origlabelcref{#1}}
\usepackage[disable]{todonotes}

\makeatletter
\newcommand*{\addFileDependency}[1]{%
  \typeout{(#1)}%
  \@addtofilelist{#1}%
  \IfFileExists{#1}{}{\typeout{No file #1.}}%
}
\makeatother

\input{xr-labels-supplementary}

\crefname{figure}{Fig.}{Figs.}
\Crefname{figure}{Figure}{Figures}
\crefname{equation}{Eq.}{Eqs.}
\Crefname{equation}{Equation}{Equations}
\crefname{table}{Tab.}{Tabs.}
\Crefname{table}{Table}{Tables}
\crefname{section}{Sec.}{Secs.}
\Crefname{section}{Section}{Sections}

\newcommand*{\llg}{\textit{LLG}\xspace}
\newcommand*{\egg}{\textit{egg}--model\xspace}
\newcommand*{\espresso}{\textit{ESPResSo}\xspace}
\newcommand*{\myu}{\mu_{0}}
\newcommand*{\neel}{N\'eel\xspace}
\newcommand*{\kb}{k_\text{B}}
\newcommand*{\ku}{K_\text{u}}
\newcommand*{\ms}{M_\text{s}}
\newcommand*{\vm}{V_\text{m}}
\newcommand{\bh}[2][]{\boldsymbol{H}_{\textup{#2}\if\relax\detokenize{#1}\relax\else,#1\fi}}

\newcommand*\h[1]{H_{\text{#1}}}

\newcommand*\bv[1]{\boldsymbol{#1}}
\newcommand*\bdv[1]{\dot{\boldsymbol{#1}}}

\begin{document}

\title{Resonance, losses, and fragmentation of dipolar chain networks in magnetic fluids}

\author{Santiago Helbig}
\email[Contact author: ]{santiago.helbig@univie.ac.at}
\affiliation{University of Vienna, Faculty of Physics, Physics of Functional Materials, Kolingasse 14-16, 1090 Vienna, Austria}
\affiliation{University of Vienna, Vienna Doctoral School in Physics, Boltzmanngasse 5, 1090 Vienna, Austria}

\author{Andrey A. Kuznetsov}
\affiliation{University of Vienna, Faculty of Physics, Computational and Soft Matter Physics, Kolingasse 14-16, 1090 Vienna, Austria}

\author{Deniz Mostarac}
\affiliation{University of Edinburgh, School of Chemistry, David Brewster Rd, Edinburgh EH9 3FJ, United Kingdom}

\author{Claas Abert}
\affiliation{University of Vienna, Faculty of Physics, Physics of Functional Materials, Kolingasse 14-16, 1090 Vienna, Austria}

\author{Sofia S. Kantorovich}
\affiliation{University of Vienna, Faculty of Physics, Computational and Soft Matter Physics, Kolingasse 14-16, 1090 Vienna, Austria}

\author{Dieter Suess}
\affiliation{University of Vienna, Faculty of Physics, Physics of Functional Materials, Kolingasse 14-16, 1090 Vienna, Austria}

\date{\today}

\begin{abstract}
    In this work, we simulate magnetic nanoparticles to study the effect of particle interactions on the dynamic response, agglomeration, and energy dissipation of magnetic fluids at finite temperatures.
We find that, in zero field, the dynamic susceptibility resolves both the resonance of the magnetic moment and the slower \neel and Brownian relaxation within a single simulation spanning about seven orders of magnitude in frequency.
With larger magnetic moments, which lead to stronger dipole-dipole interactions, chains and clusters of particles become more stable, even though the particles are superparamagnetic on the Brownian time scale, and the gap between the resonance and the relaxation peaks in the dynamic susceptibility widens.
Under a driving field, dipolar interactions in a chain network add a second collective resonance at about three times the single-particle resonance frequency. Close to the chain resonance, the driven losses exceed those of the non-interacting particles. At low field amplitudes and well below the resonance frequency, the network freezes the magnetization and strongly suppresses the losses.
These simulations simultaneously integrate the translation and rotation of the particles with Langevin dynamics and the dynamics of the magnetic moment with the stochastic Landau--Lifshitz--Gilbert equation, such that the internal and mechanical degrees of freedom relax against each other instead of through an assumed relaxation time.
A comparison with the \egg, which omits the high-frequency terms in the magnetization dynamics, shows that these terms shape the driven response of interacting particles, not only at gigahertz frequencies.

\end{abstract}

\maketitle
\noeqref{eq:dip_omega,eq:edh,eq:gauss,eq:hbarnett,eq:heff0,eq:htherm,eq:sigma} %

\section{Introduction}\label{intro}
Ferrofluids, or magnetic colloids, consist of single-domain magnetic nanoparticles (MNPs) dispersed in a carrier fluid. Among functional materials, they reside at the overlap of molecular and magnetization dynamics. The well-defined response of MNPs to applied fields makes them suitable for various applications such as magnetic resonance imaging, magnetic particle imaging, and magnetic hyperthermia~\cite{wust_hyperthermia_2002, pankhurst_applications_2003,perigo_fundamentals_2015}.

Finding the right setup for any given task can be difficult, especially as applications have different prerequisites, such as material parameters, biocompatibility, and structure.
Computational simulations can help in the search for the optimal parameter set, with the prerequisites as constraints of the optimization problem~\cite{mostarac_perspective_2026}.

Many works have studied MNPs via coupled magnetomechanical simulations~\cite{usov_dynamics_2012,ruta_unified_2015,usadel_dynamics_2015,usadel_dynamics_2017,shasha_nonequilibrium_2021,helbig_self-consistent_2023,durhuus_conservation_2024} and via experiments for the application of magnetic hyperthermia~\cite{maier-hauff_efficacy_2011,vilas-boas_magnetic_2020}. In recent years, studies have analyzed different particle shapes~\cite{usov_heating_2020,durhuus_magnetic_2024,scheibler_synthetic_2025,scheibler_approaching_2025} as well as particle interaction and agglomeration~\cite{durhuus_simulated_2021,ortega-julia_estimating_2023,wolfschwenger_molecular_2024,durhuus_nerelaxation_2025,khelfallah_hard_2026}.
Some of these studies address relaxation and structure formation, and the magnetic resonance of a coupled particle has been studied for a single particle in vacuum~\cite{keshtgar_magnetomechanical_2017}, but they have not analyzed the driven response of interacting particles across the magnetic resonance and what is lost when it is omitted, as in the widely used \egg~\cite{shliomis_theory_1994}.

In this work, we present a multi-scale numerical model that captures a wide range of processes relevant for MNPs by combining magnetization dynamics using the Landau--Lifshitz--Gilbert equation (\llg) with molecular dynamics, thermal fluctuations, and particle interactions.
Within a single simulation, the zero-field dynamic susceptibility shows the characteristic magnetic processes, from magnetic resonance to high-anisotropy \neel relaxation, which result in two peaks five orders of magnitude apart.
Although the particles are superparamagnetic on the Brownian time scale, they agglomerate.
Then the interacting particles are exposed to driving fields from \si{\mega\hertz} to \si{\giga\hertz} frequencies and their response is compared for the coupled \llg model and the \egg under identical conditions. A chain network introduces a second collective resonance at about three times the frequency of the single-particle resonance. Close to this chain resonance the losses of the interacting particles exceed those of the non-interacting ones and near the single-particle resonance the precession fragments the network. The \egg captures none of these effects.

The implementation of detailed magnetization dynamics into an established molecular dynamics package \espresso~\cite{weik_espresso_2019,yanez_espresso_2024} also allows for parallelization via MPI (message passing interface) and GPU support and is interoperable with various integration schemes, hydrodynamics, and electrostatics. We provide this feature as an open-source extension~\cite{helbig_llg_model_2026}.

\Cref{sec:model} explains the model and its principal equations of motion (\cref{sec:mod_eom}) as well as the concepts of characteristic time scales (\cref{sec:mod_rel}) and dynamic susceptibility (\cref{ssec:susc}).
In \cref{sec:results}, we present the zero-field response (\cref{ssec:res_susc}), the impact of interactions on the systems (\cref{ssec:inter}), and field-driven effects in clusters (\cref{sec:drive}).

We conclude our study in \cref{sec:conclusion}. In the \hyperref[app:appendix]{Appendix}, we provide the integration algorithm of the simulation (\cref{sapp:vv}).
The Supplemental Material contains the verification test cases with their results and interpretation (\cref{ssup:res_verify}), the derivation of the energy loss channels (\cref{ssup:e}), energy loss maps at lower frequencies (\cref{fig:PSP}), and the derivation of the critical frequency for field-induced magnetic reversal (\cref{ssup:fcrit}).
\footnote{See Supplemental Material at [URL will be inserted by publisher] for the verification test cases, the derivation of the energy loss channels and of the critical frequency, energy loss maps at lower frequencies, and two videos of the driven chain network, which includes Refs.~\cite{carrey_simple_2011,coffey_langevin_2003,coffey_thermal_2012,kawai_degenerate_2020,khintchine_korrelationstheorie_1934,kikuchi_minimum_1956,kuznetsov_equilibrium_2018,lyutyy_dissipation-induced_2019,pfeiffer_determination_1990,sharrock_time_1994,stoner_mechanism_1948,welch_use_1967}.}

\section{Model}\label{sec:model}

The model presented in this work is part of a broader magnetodynamics package~\cite{mostarac_thermal_2025,pyanzina_dynamic_2025}, which implemented a stochastic Stoner--Wohlfarth model and the \egg, respectively, built for the \espresso-framework \cite{weik_espresso_2019,yanez_espresso_2024}. The original \espresso only included the tools to simulate magnetic particles with a rigid dipole moment, i.e., the dipole moment is fixed to the lattice of the particle as the particle rotates.
The code is publicly available on Zenodo~\cite{helbig_llg_model_2026} (based on \espresso 5.0.0).
We extended the existing rigid dipole model to include magnetization dynamics by decoupling the magnetic dipole moment from the particle's lattice and implementing the Landau--Lifshitz--Gilbert equation \cite{landaulifshitz1935,gilbert1955lagrangian,gilbert2004phenomenological} for updating the magnetic moment separately from the particle's mechanical rotation.
Thus, in the numerical model the state of the particle at a point in time $t$ is defined by three vectors: position $\boldsymbol{x}$, unit vector $\boldsymbol{n}$ for the orientation of the magnetic anisotropy axis and unit vector $\boldsymbol{m}$ for the orientation of the magnetic moment.
For clarity, all equations in this work are presented for the case of homogeneously magnetized spherical particles with uniaxial anisotropy. Due to rotational symmetry, the orientation of the particle can be defined by the magnetic anisotropy axis alone (see \cref{sec:field_terms}). We will also refer to this axis as the easy axis throughout this paper.

\subsection{Equations of motion}\label{sec:mod_eom}

In order to update the rotation of the anisotropy axes of the particles, we derived the rotational equation of motion from the conservation of angular momentum \cite{usadel_dynamics_2015,helbig_self-consistent_2023}. Including the rotational inertia of the particle leads to a second-order differential equation
\begin{equation}\label{eq:eom}
	I \dot{\boldsymbol{\omega}} =
	\frac{\ms \vm}{\gamma} \bdv{m}
	+ \myu \ms \vm \boldsymbol{m} \times \bh{ext}
	-\zeta_\text{r} \boldsymbol{\omega}\;.
\end{equation}
The term on the left-hand side represents inertia, where $I$ is the moment of inertia tensor, which reduces to a scalar for spherically symmetric particles and $ \boldsymbol{\omega}$ is the angular velocity at which the easy axis $\bv{n}$ rotates. The dot above the variables indicates the first derivative with respect to time.

The first term on the right-hand side (RHS) describes the Einstein--de Haas torque, which accounts for transfer of angular momentum from the magnetic spins to the particle's lattice. Here, $\ms$ is the saturation magnetization, $\vm$ is the magnetic volume of the particle, $\bdv{m}$ is the rate of change of the magnetization direction and can be directly calculated with the \llg (see \cref{eq:rllg}), which will be defined later in this section. $\gamma$ is the gyromagnetic ratio of the electron $\SI{176e9}{\per\second\per\tesla}$.
The second term on the RHS is the magnetic torque from external magnetic fields $\bh{ext}$, e.g., the Zeeman $\bh{zee}$ and the dipole--dipole field $\bh{dip}$, where $\myu$ is the vacuum permeability.
The last term on the RHS is the damping torque related to surface friction, where $\zeta_\text{r}$ is the rotational friction coefficient (see \cref{eq:rfric}).

Solving this system for $\boldsymbol{\omega}$, the update of the direction of the easy axis can be calculated by
\begin{equation}\label{eq:nomega}
	\bdv{n} = - \boldsymbol{n} \times \boldsymbol{\omega}\;.
\end{equation}

Similarly to \cref{eq:eom}, for translation, Newton's second law is used
\begin{equation}
	\mathcal{M} \bdv{v} = -\grad{\Phi} - \zeta_\text{t} \boldsymbol{v}\;,
\end{equation}
where $\mathcal{M}$ is the mass of the particle and $\boldsymbol{v}$ is the velocity of the particle. The gradient of the interaction potentials $\grad{\Phi}$ results in the force acting on the particle. The interaction potentials are defined in \cref{sec:p_inter}. $\zeta_\text{t}$ is the translational friction coefficient (see \cref{eq:tfric}).

The numerical integrator solves this system of equations of motion for each individual particle.

\subsection{Landau--Lifshitz--Gilbert equation}
\begin{figure}[H]
	\centering
	\includegraphics[width=\linewidth]{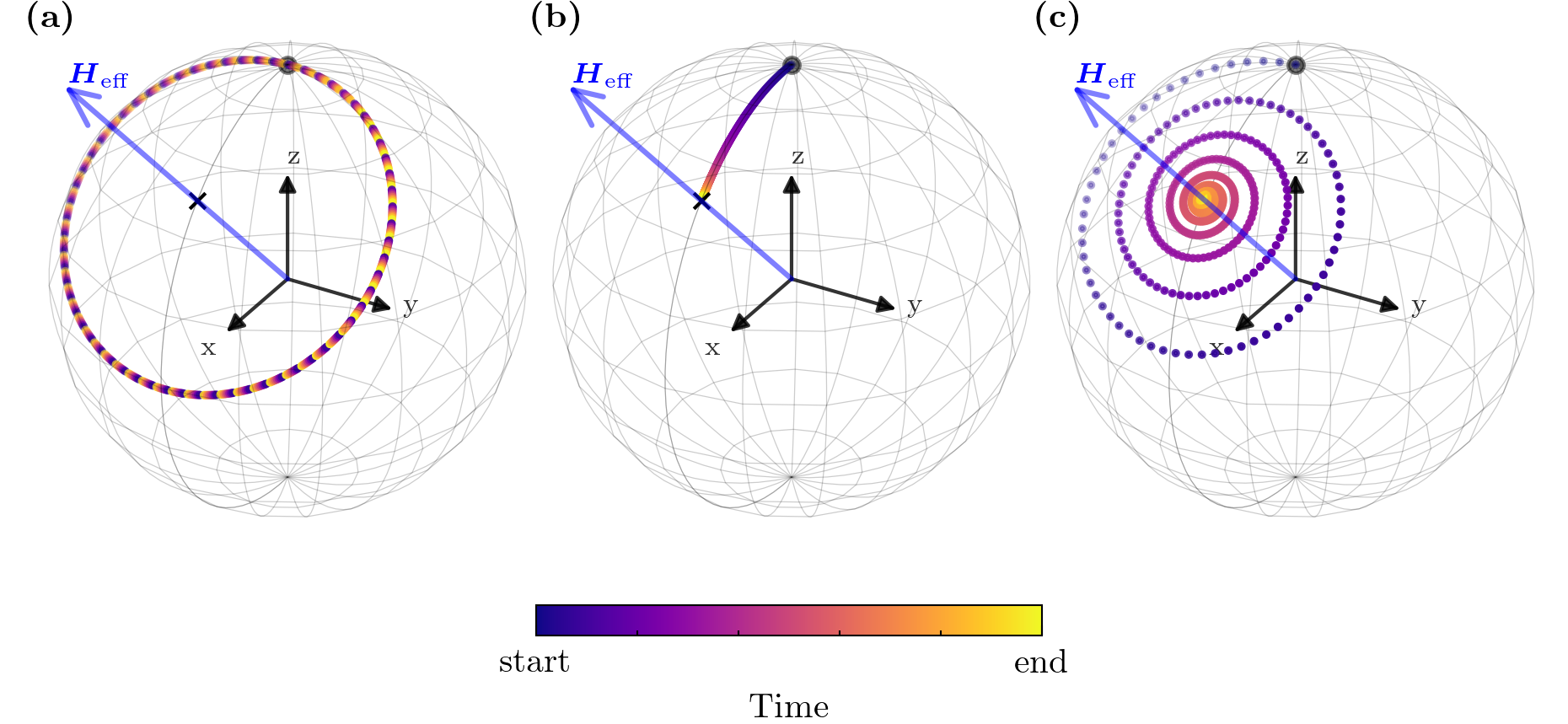}
	\caption[llg]{The individually resolved precession (a) and damping motion (b) of the magnetization dynamics according to the \llg. The initial orientation points to the sphere's ``north'' pole and is aligned with the z-axis. Subfigure (c) shows the spiraling motion of the magnetic moment calculated with the \llg and low damping. The magnetization slowly spirals into the direction of the effective field $\bh{eff}$, shown as the blue arrow.}
	\label{fig:llg}
\end{figure}

In magnetic materials, the magnetic moment can decouple from the particle's lattice, giving rise to magnetization dynamics. This decoupling is especially easy for soft magnetic materials and small particles.
The decoupled dipole moment introduces two degrees of freedom to the model in addition to the rotation and translation of the particle. Therefore, it requires another equation for integrating the motion of the magnetization, the Landau--Lifshitz--Gilbert equation (\llg). The \llg is the foundation of micromagnetics and predicts the change in the orientation of magnetization over time depending on an effective field. The \llg in its explicit form is defined as
\begin{equation}\label{eq:rllg}
	\bdv{m} = - \frac{\myu \gamma}{1 + \alpha^2} \boldsymbol{m} \times \bh{eff} - \frac{\alpha \myu \gamma}{1 + \alpha^2} \; \boldsymbol{m} \times (\boldsymbol{m} \times \bh{eff}),
\end{equation}
where
$\alpha$ is the phenomenological and material dependent (Gilbert--)damping constant \cite{gilbert2004phenomenological}	%
and $\boldsymbol{H}_\text{eff}$ is the effective field.
The first term of the \llg describes the precession and the second term describes the damping motion of the magnetization, the resulting spiraling path is depicted in \cref{fig:llg}.

In order to emphasize the parallels between mechanical rotation in \cref{eq:nomega} and the motion of the magnetization, Durhuus \textit{et al.} \cite{durhuus_conservation_2024} lifted the angular velocity of the magnetic moment $\boldsymbol{\omega}_m$ out of the \llg
\begin{align}\label{eq:dip_omega}
	\bdv{m} &= - \boldsymbol{m} \times \boldsymbol{\omega}_m \\
	\boldsymbol{\omega}_m &= \frac{\myu \gamma}{1 + \alpha^2} ( \bh{eff} + \alpha \; (\boldsymbol{m} \times \bh{eff}))\;.
\end{align}

Throughout this work, the \llg, the time derivative $\bdv{m}$, and equations of motion are solved in the laboratory frame of reference.

\subsection{Field terms} \label{sec:field_terms}
The effective field in the \llg consists of several contributions in our simulations.

First, the applied external magnetic field (or Zeeman field) can be time-dependent and is here a sinusoidal field
\begin{equation}\label{eq:zee_field}
    \bh{zee}(t) = \boldsymbol{h} H_0 \sin(2 \pi f t)\;.
\end{equation}
Here, $\boldsymbol{h}$ is a unit vector in the axis of the field (in the simulation it is usually the x-axis) and $H_0$ is the amplitude and $f$ is the frequency of the external field.

For a system of interacting particles, the dipolar stray field is defined as
\begin{equation}
    \bh[i]{dip} = \frac{1}{4 \pi} \sum_{j \neq i} \left [ \frac{3 (\boldsymbol{\mu}_{j} \cdot \boldsymbol{r}_{ij}) \boldsymbol{r}_{ij} }{r_{ij}^5} - \frac{\boldsymbol{\mu}_{j}}{r_{ij}^3} \right]\;.
\end{equation}
The field acting on particle $i$ is calculated as the sum of the fields generated by the magnetic moments $\bv{\mu}_{j}$ of all other particles $j$.
These first two field components also appear as the external field in \cref{eq:eom}.

The anisotropy field for uniaxial crystalline anisotropy is defined as
\begin{equation}
    \bh{ani} = \frac{2 \ku}{\myu \ms} (\boldsymbol{m} \cdot \boldsymbol{n}) \boldsymbol{n}\;,
\end{equation}
with $\ku$ denoting the uniaxial crystalline anisotropy constant. %

In addition, the rotation of the particle induces an effective magnetization in the material, the Barnett effect~\cite{barnett_magnetization_1915}, which we account for with the Barnett field, which acts as an additional damping correction term on the motion of the magnetization relative to the particle's lattice. In the laboratory frame of reference it is defined as
\begin{equation}\label{eq:hbarnett}
    \bh{Barnett} = - \alpha \frac{\boldsymbol{m} \times \boldsymbol{\omega}}{\gamma \myu}\;.
\end{equation}

The mechanical rotation of the particle enters only through the co-rotating anisotropy axis $\boldsymbol{n}$ in the anisotropy field $\h{ani}$ and through the Barnett field $\h{Barnett}$, which is needed for a physically meaningful absorption spectrum~\cite{keshtgar_magnetomechanical_2017}.

The total effective field in the absence of thermal fluctuations is made up of the field contributions mentioned above
\begin{equation}\label{eq:heff0}
	\bh{eff,0} = \bh{ani} + \bh{zee} + \bh{dip} + \bh{Barnett}\;.
\end{equation}

Another effect related to the Barnett field is the Einstein--de Haas torque~\cite{einstein_experimental_1915}, where the change in magnetization causes a torque on the particle
\begin{equation}\label{eq:edh}
    \boldsymbol{\Gamma}_{\text{EdH}} = - \bdv{S} = \frac{\ms \vm}{\gamma} \bdv{m}\;,
\end{equation}
where $\bdv{S}$ denotes the rate of change of angular momentum associated with the magnetic moment and $\gamma$ is the gyromagnetic ratio as described in \cref{eq:eom}. With our sign convention $\gamma > 0$ the angular momentum of the electron is $\bv{S} = - \frac{\ms \vm}{\gamma} \bv{m}$, since the magnetic moment and the angular momentum of the electron are antiparallel. This torque is already included in \cref{eq:eom}.

These two processes conserve the total angular momentum by transferring angular momentum between the particle's crystal lattice and the dipole moment, and do not result in an external energy input.
The energy exchanged through this magnetomechanical coupling is dissipated via Gilbert damping~\cite{durhuus_conservation_2024}.

\subsection{Temperature}

Generally, material parameters and the viscosity of the surrounding fluid are temperature dependent. However, in this numerical model these parameters have to stay constant throughout.

Thermal fluctuations act on two levels: on the particle as a whole, through its interaction with the carrier fluid, and on the magnetic moment within the particle, through its coupling to internal degrees of freedom. The dipole moment is most commonly treated by adding a stochastic torque to the rotation of the dipole or by introducing an additional stochastic field term in the \llg. We follow the latter approach as in Leliaert \textit{et al.}~\cite{leliaert_adaptively_2017}, who implement the stochastic \llg, in which an uncorrelated stochastic field is generated by drawing random vectors at each integration step, similar to the mechanical force and torque acting on the particle
\begin{equation}
	\bh{th} = \boldsymbol{\xi} \sqrt{\frac{2 \alpha \kb T}{ \myu^2 \ms \gamma \vm \Delta t}}\;,
\end{equation}
where $\kb$ is the Boltzmann constant, $T$ is the simulated constant temperature, $\Delta t$ is the integration time step, and $\boldsymbol{\xi}$ is a random Cartesian vector drawn from a standard multivariate normal distribution each time step
\begin{equation}\label{eq:gauss}
	\boldsymbol{\xi} \sim N (\boldsymbol{0}, \openone)\;.
\end{equation}

The stochastic thermal field has zero mean
\begin{equation}
	\langle \bh{th} \rangle = \boldsymbol{0}\;,
\end{equation}
and satisfies the fluctuation--dissipation theorem
\begin{equation}\label{eq:htherm}
	\langle H_{\text{th},i}^{(k)}(t_0) \, H_{\text{th},j}^{(l)}(t_1)\rangle = \frac{2\alpha \kb T}{\myu^2 \ms \gamma \vm}\,\delta(t_1-t_0)\,\delta_{ij}\,\delta_{kl}\;.
\end{equation}
Here, $i,j$ denote Cartesian components and $k,l$ label the particles, expressing that
the thermal field is drawn independently for each particle and each spatial direction.

For the numeric integrator we use ``magnetic friction'', similar to mechanical friction coefficients, to scale the magnetic thermal field each time step
\begin{equation}
	\zeta_\text{m} = \frac{\alpha}{\myu^2 \ms \vm \gamma}\;.
\end{equation}

The thermal field is added to the effective field for the stochastic \llg~\cite{william_fuller_brown_thermal_1963}
\begin{equation}\label{eq:heff2}
	\bh{eff} = \bh{ani} + \bh{zee} + \bh{dip} + \bh{Barnett} + \bh{th}\;.
\end{equation}

The effect of thermal fluctuations on the mechanical behavior of a sphere can be summarized with the thermal force and torque
\begin{equation}
	\langle \boldsymbol{\Gamma}_{\text{th}} \rangle = \langle \boldsymbol{F}_{\text{th}} \rangle = \boldsymbol{0}\;,
\end{equation}
\begin{equation}
	\zeta_\text{t} = 6 \pi \eta a_\text{h}; \quad \langle F_{\text{th}, i}^{(k)} (t_0) F_{\text{th}, j}^{(l)} (t_1) \rangle = 2 \kb T \zeta_\text{t} \delta (t_1 - t_0 ) \delta_{ij}\,\delta_{kl}\;,
    \label{eq:tfric}
\end{equation}
\begin{equation}
	\zeta_\text{r} = 8 \pi \eta a_\text{h}^3; \quad \langle \Gamma_{\text{th}, i}^{(k)} (t_0) \Gamma_{\text{th}, j}^{(l)} (t_1) \rangle = 2 \kb T \zeta_\text{r} \delta (t_1 - t_0 ) \delta_{ij}\,\delta_{kl}\;.
    \label{eq:rfric}
\end{equation}

The equations of motion for rotation and translation include the additional stochastic torque and force, respectively, to take their Langevin form 
\begin{equation}
	I \bdv{\omega} =
	\ms\vm\frac{ \bdv{m}}{\gamma}
	+ \myu\ms\vm \boldsymbol{m} \times \bh{ext}
	-\zeta_\text{r} \boldsymbol{\omega} + \boldsymbol{\Gamma}_{\text{th}}\;,
\end{equation}
\begin{equation}
	\mathcal{M} \bdv{v} = -\grad{\Phi}(x) - \zeta_\text{t} \boldsymbol{v} + \boldsymbol{F}_{\text{th}}\;.
\end{equation}

\subsection{Particle interaction}\label{sec:p_inter}
\espresso already provides the tools to simulate and track dipole--dipole interactions (DDI) between particles,
\begin{equation}
	\Phi_{\text{dip}} = \frac{\myu}{4 \pi\, r_{ij}^3} \left[ (\boldsymbol{\mu}_i \cdot \boldsymbol{\mu}_j) - 3 (\boldsymbol{\mu}_{i} \cdot \boldsymbol{\hat{r}}_{ij}) (\boldsymbol{\mu}_{j} \cdot \boldsymbol{\hat{r}}_{ij}) \right]\,,
\end{equation}
where $\boldsymbol{\mu}_{i} = \boldsymbol{m}_{i}\, \ms \vm$ is the total magnetic moment of the particle $i$, $\boldsymbol{r}_{ij}$ is the separation vector between particles $i$ and $j$ of magnitude $r_{ij} = \norm{\boldsymbol{r}_{ij}}$, and $\boldsymbol{\hat{r}}_{ij}$ denotes the corresponding unit vector.

The dipole--dipole interactions are calculated for all pairs of particles with the minimum-image convention, resulting in an $\mathcal{O}(N^2)$ algorithm, which can use \espresso's GPU acceleration.

To characterize the tendency of particles to agglomerate, it is helpful to define the dimensionless dipolar coupling parameter
\begin{equation}\label{eq:lambda}
    \lambda = \frac{\myu}{4 \pi} \frac{ ( \ms \vm )^2 }{(2 a_\text{h})^3 \kb T} \;,
\end{equation}
evaluated at the contact distance $2 a_\text{h}$ of two particles, where $a_\text{h}$ is the hydrodynamic radius. For a monodisperse suspension this parameter is well defined. A useful threshold to keep in mind is $\lambda \approx 4$, where chains start to form~\cite{weis_chain_1993}.

A standard model for the steric interaction of spherical particles is the Lennard-Jones (LJ) potential \cite{lennard-jones_cohesion_1931}
\begin{equation}\label{eq:lj}
	\Phi_{\text{LJ}}(r_{ij}) = 4 \epsilon \left[ \left( \frac{\sigma_{\text{LJ}}}{r_{ij}} \right)^{12} - \left( \frac{\sigma_{\text{LJ}}}{r_{ij}} \right)^{6} \right]\,,
\end{equation}
where $\epsilon$ sets the energy scale and $\sigma_{\text{LJ}}$ sets the particle size.
However, its attractive tail, $r_{ij}^{-6}$, would contribute to particle aggregation. To ensure that clustering in our simulations arises strictly from dipole--dipole interactions, we instead use the purely repulsive Weeks--Chandler--Andersen (WCA) potential \cite{weeks_role_1971}
\begin{equation}
	\Phi_{\text{WCA}} = \begin{cases}
		4 \epsilon \left[ \left( \frac{\sigma_{\text{LJ}}}{r_{ij}} \right)^{12} - \left( \frac{\sigma_{\text{LJ}}}{r_{ij}} \right)^{6} + \frac{1}{4} \right], & r_{ij} < 2^{1/6}\sigma_{\text{LJ}} \\
		0, & \text{otherwise}\,,
	\end{cases}
\end{equation}
obtained from \cref{eq:lj} by truncating at the potential minimum and shifting by $\epsilon$, so that both the potential and the force vanish continuously at $r_{ij} = 2^{1/6}\sigma_{\text{LJ}}$.
We choose the size parameter as $\sigma_{\text{LJ}} = 2 a_\text{h} 2^{-1/6}$, with $a_\text{h}$ the hydrodynamic radius, such that the potential vanishes at the contact distance $r_{ij} = 2 a_\text{h}$. Together with a large energy scale $\epsilon = \SI{1e-17}{\joule}$, following \cite{durhuus_dipolar_2026}, the repulsion rises steeply at contact and the WCA potential approaches a hard-sphere interaction while remaining continuous and differentiable.

\begin{figure}[H]
	\centering
	\includegraphics[width=1\linewidth]{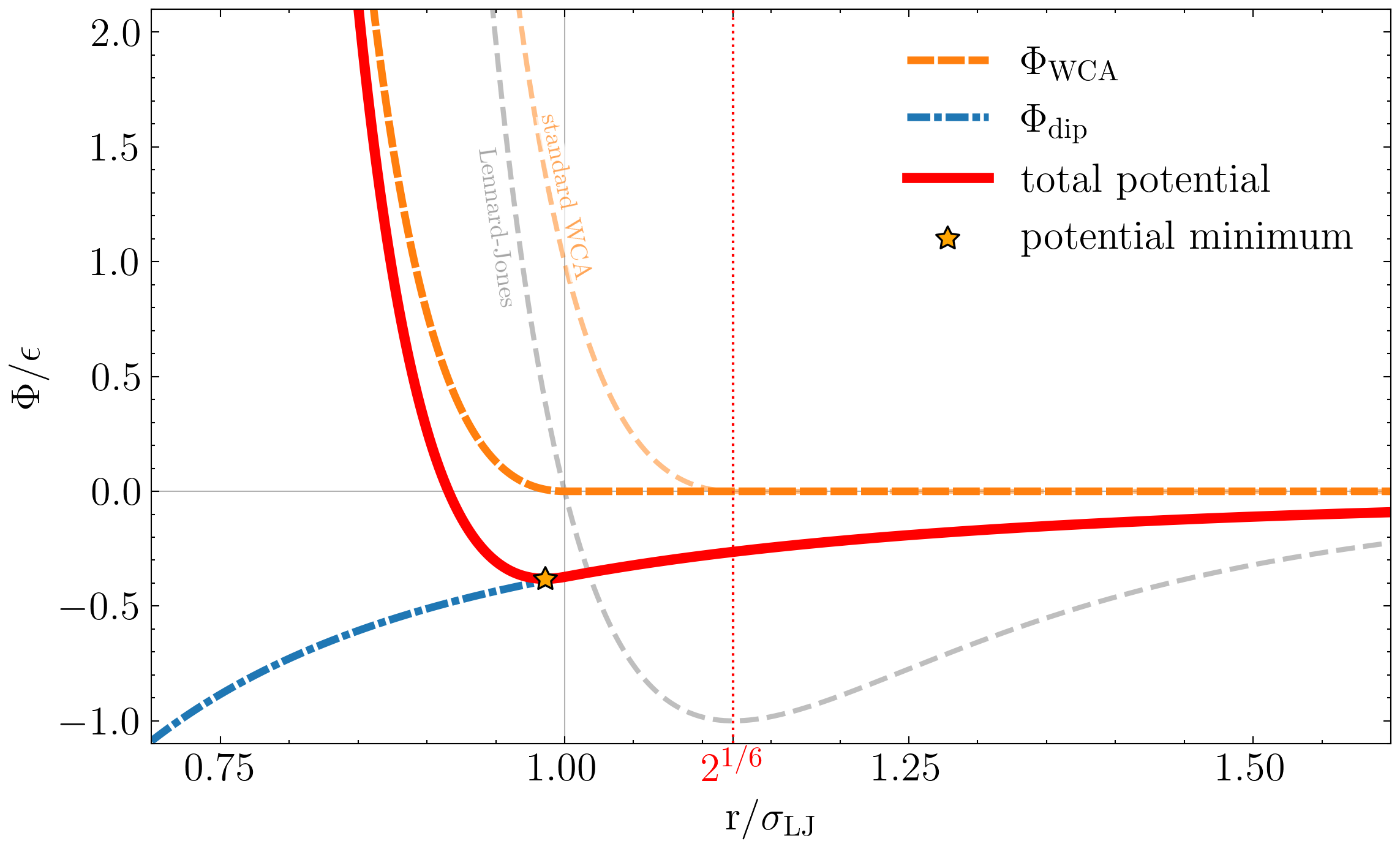}
	\caption[Potentials]{A schematic of the total potential (red line) and its contributions: the strictly repulsive rescaled WCA potential $\Phi_{\text{WCA}}$ (dashed orange line) and the dipolar potential $\Phi_{\text{dip}}$ (dash-dotted blue line). The dipolar potential drawn here is evaluated for the head-to-tail configuration and strictly attractive. The minimum of the total potential is indicated by a star. The plot also shows the standard WCA potential (thin dashed orange line) and the Lennard-Jones potential (thin dashed grey line), typically used in molecular dynamics simulations.}
	\label{fig:potentials}
\end{figure}
\Cref{fig:potentials} compares the LJ potential, the standard WCA potential and the rescaled WCA potential used here, together with the dipolar contribution evaluated in the head-to-tail configuration. For clarity, the figure uses an $\epsilon$ two orders of magnitude smaller than in the simulations, because at the simulated value the repulsion exceeds the dipolar interaction by many orders of magnitude at contact. The dipolar interaction, the WCA repulsion, and the thermal fluctuations together govern the self-assembly of the particles.

\subsection{Characteristic time scales}\label{sec:mod_rel}
\begin{figure}[H]
	\centering
	\includegraphics[width=1\linewidth]{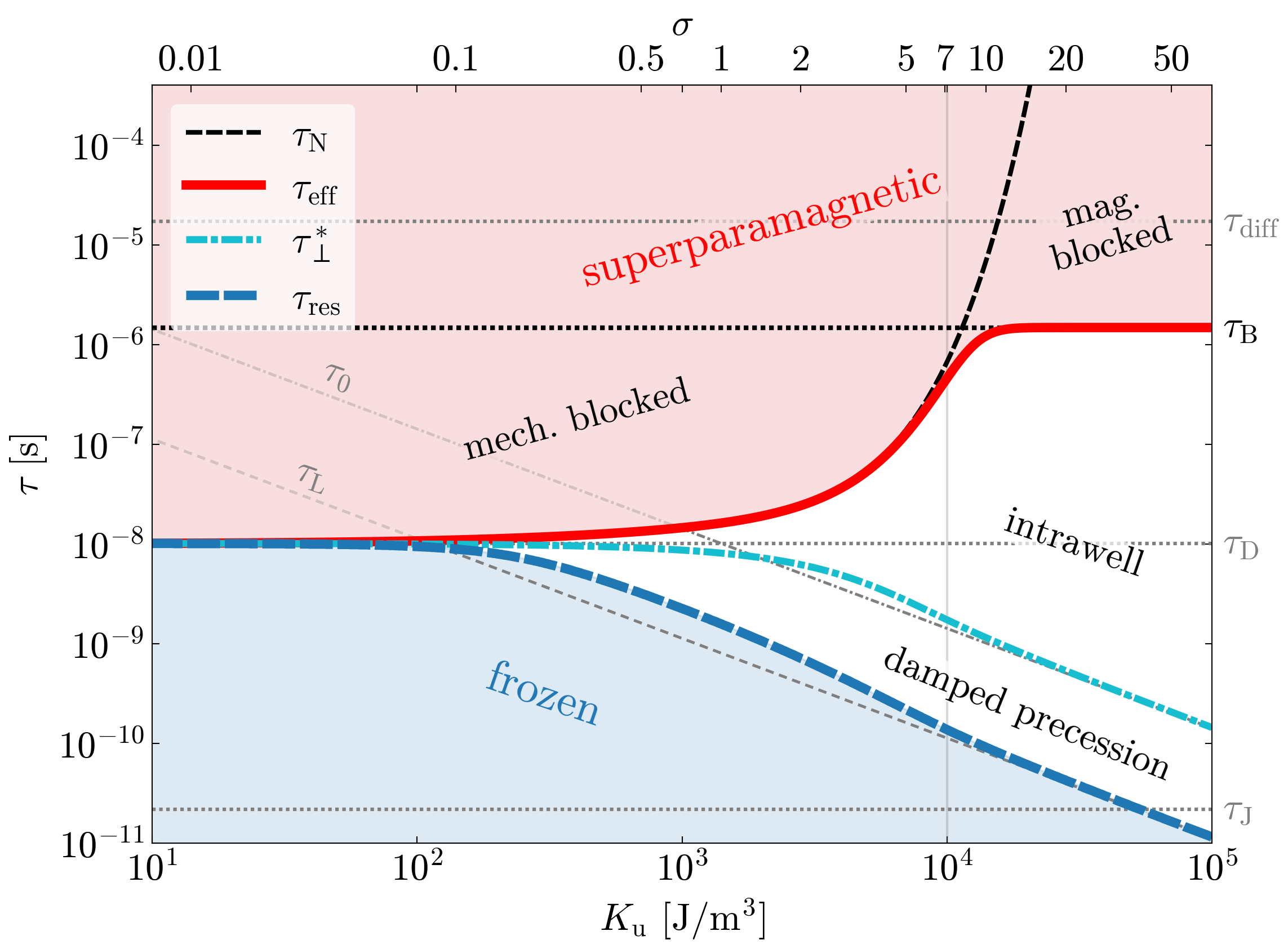}
	\caption[Characteristic times]{The characteristic times present in the simulation model with a thermal field and depending on the uniaxial anisotropy constant, most notably the \neel $\tau_\text{N}$ (dashed black line), Brownian $\tau_\text{B}$ (densely dotted black line), and their combined effective time $\tau_\text{eff}$ (red line).
    The shorter time scales are the intrawell relaxation time $\tau_\perp^*$ (cyan dash-dotted line), which approximates the precession-damping time $\tau_0$ (dash-dotted grey line) at large $\sigma$, and the transverse resonance time $\tau_\text{res}$ (blue dashed line), which approximates the inverse Larmor angular frequency $\tau_\text{L}$ (dashed grey line).
    The time scales independent of $\ku$ are all constant dotted horizontal lines.
    At small $\sigma$, the magnetic time scales converge to the Debye time $\tau_\text{D}$ (densely dotted grey line). The fastest time scale in our simulations is the inertial decay time $\tau_\text{J}$ (dotted grey line at the bottom of the plot). The slowest time scale is the translational diffusion time $\tau_\text{diff}$ (dotted grey line at the top of the plot).
    The secondary x-axis on top shows $\sigma$-values calculated for $T = \SI{310}{\kelvin}$ based on the parameter set in \cref{sec:results}. A vertical grey guiding line at $\ku = \SI{10}{\kilo\joule\per\cubic\meter}$ is there to help understand the results of \cref{fig:dyn_susc_comp}.
    }
	\label{fig:rel_time}
\end{figure}

Adding thermal fluctuations to the system naturally introduces characteristic relaxation processes, see \cref{fig:rel_time}. Most prominent are the Brownian relaxation time for mechanical rotation of the particle and the \neel relaxation time for the internal magnetization processes.

The Brownian, or mechanical, relaxation time characterizes the rotational diffusion of the particle in the carrier fluid and is given by
\begin{equation}
    \tau_\text{B} = \frac{3 \eta V_\text{h}}{\kb T}\;,
\end{equation}
where $\eta$ is the dynamic viscosity of the carrier fluid and $V_\text{h}$ the hydrodynamic volume of the particle.

Analogous to the Brownian relaxation time, the free rotational diffusion of the magnetic moment is characterized by the Debye time
\begin{equation}
	\tau_\text{D} = \frac{(1+\alpha^{2})\,\ms\vm}{2\,\alpha\,\gamma\,\kb T}\;.
\end{equation}
In the absence of an external field, the anisotropy sets the precession-damping time
\begin{equation}\label{eq:t0}
    \tau_0 = \frac{(1 + \alpha^2)\ms}{2\alpha\gamma\ku}\;,
\end{equation}
which is the time over which the magnetization spirals into the effective-field direction (see \cref{fig:llg}).
The two are related by $\tau_\text{D} = \sigma\,\tau_0$, where
\begin{equation}\label{eq:sigma}
    \sigma = \frac{\ku \vm}{\kb T}
\end{equation}
is the reduced energy barrier, i.e. the ratio of the anisotropy energy to the thermal energy.

For the magnetic relaxation process, we use the interpolated \neel relaxation time from Cregg \textit{et al.} \cite{cregg_approximate_1994},
\begin{equation} \label{eq:neel}
    \tau_\text{N} = \tau_\text{D} \frac{\text{e}^\sigma - 1}{2 \sigma} \left[ \frac{1}{1 + 1/\sigma} \sqrt{\frac{\sigma}{\pi}} + 2^{-\sigma -1} \right]^{-1}\;,
\end{equation}
which describes the thermally activated reversal of the magnetic moment across the anisotropy energy barrier. It is valid over the full range of $\sigma$, reducing to the free-diffusion limit $\tau_\text{N} \to \tau_\text{D}$ for $\sigma \ll 1$ and to the asymptotic result of Brown \cite{william_fuller_brown_thermal_1963} for $\sigma \gg 1$.

Whether Brownian or \neel relaxation dominates depends on the size of the particle and the time scale of observation. Since both channels operate in parallel, the effective relaxation time is set by the shorter of the two~\cite{shliomis_theory_1994}
\begin{equation}\label{eq:rel_time}
    \tau_\text{eff} = \frac{\tau_\text{N} \tau_\text{B}}{\tau_\text{N} + \tau_\text{B}}\;.
\end{equation}
The crossover from viscous friction losses to magnetic losses is therefore gradual, occurring as $\tau_\text{N}$ becomes comparable to $\tau_\text{B}$.

The precession of the magnetization is characterized by the ferromagnetic-resonance (FMR) time scale, the inverse Larmor angular frequency
\begin{equation}\label{eq:tL}
    \tau_\text{L} = \frac{1 + \alpha^2}{\gamma B_\text{eff}}\;.
\end{equation}
The factor $1+\alpha^2$ is the Gilbert renormalization of the gyromagnetic ratio, which arises when the \llg is written in explicit form.

In the simplest model we retain only the anisotropy field and the thermal field. The latter has zero mean and, to leading order at low temperature, leaves the precession frequency unshifted, so $B_\text{eff} = 2\ku/\ms$. Since $\tau_\text{L}$ and $\tau_0$ are built from the same material parameters, the two are not independent,
\begin{equation}
    \tau_0 = \frac{\tau_\text{L}}{\alpha} \ge \tau_\text{L}\;,
\end{equation}
where the inequality holds for the physically relevant range $\alpha \le 1$ and becomes an equality at $\alpha = 1$.

As a counterpart to $\tau_\text{eff}$, the transverse resonance time by \textit{Raikher and Shliomis} \cite{Raikher1975,raikher_effective-field_2007} governs the fast precessional motion of the magnetic moment, which dominates at short time scales
\begin{equation}
	\tau_\mathrm{res} = \frac{1}{\Omega_{\perp}} \approx \frac{\tau_\mathrm{D}}{\sqrt{\Delta}},
	\label{eq:tau_res}
\end{equation}
where $\Omega_{\perp}$ is the characteristic frequency of the transverse mode (see \cref{eq:omega_trans}) and $\Delta$ is the precession-to-damping ratio (see \cref{eq:Delta}) introduced later for the dynamic susceptibility in \cref{ssec:susc}.
The thermal spread of the moment about the easy axis softens the restoring torque, so $\tau_\text{res}$ exceeds the precession time $\tau_\text{L}$ at any finite temperature and falls toward it as $1/\sigma$.
In the opposite limit the precession becomes overdamped and below the threshold $\sigma \lesssim \sqrt{5}\,\alpha$
the resonance $\tau_\text{res}$ crosses over smoothly to $\tau_\text{D}$, as recovered from the full transverse response in \cref{ssec:res_susc}.

Without precession, as in the \egg, the moment relaxes within one energy minimum on the intrawell relaxation time
\begin{equation}\label{eq:tperp}
    \tau_\perp^* = \frac{\tau_\text{D}}{\Lambda_a}\;,
\end{equation}
where $\Lambda_a$ is an eigenvalue of the ``effective field'' problem (see \cref{eq:lambda_a} in \cref{ssec:susc}).
It tends to $\tau_\text{D}$ for $\sigma \to 0$ and to $\tau_0$ for $\sigma \gg 1$.

For agglomeration of the particles it is also useful to estimate the translational diffusion time~\cite{serantes_nanoparticle_2021}, which is similar to the Brownian relaxation time
\begin{equation}
    \tau_\text{diff} = \frac{l_\text{dip}^2\, 6 \pi \eta a_\text{h}}{\kb T},
\end{equation}
where $l_\text{dip}$ is the center-to-center distance at which the head-to-tail dipolar energy of two particles, $\myu (\ms \vm)^2 / (2\pi l_\text{dip}^3)$, equals $\kb T$~\cite{serantes_nanoparticle_2021}.

Lastly, the inertial decay time sets the shortest mechanical time scale in our system and thus informs our estimate of the integration time step
\begin{equation}
	\tau_\text{J} = \frac{I}{\zeta_\text{r}} = \frac{\rho\, a_\text{m}^2}{15\, \eta}\;,
\end{equation}
where $I$ is the moment of inertia of the spherical particle, $\rho$ its mass density and $a_\text{m} = a_\text{h}$ is the radius of the magnetic core, which in the simulations here is equal to the hydrodynamic radius as we omit an additional shell.
To guarantee stable integration with an explicit scheme, the mechanical time step must satisfy $\Delta t < 2\,\tau_\text{J}$, while the magnetic time step is bounded by the Larmor precession $\Delta t_\text{m} \lesssim \tau_\text{L}$.
The implementation also allows the magnetization to be sub-cycled within the mechanical step, but all results reported here use a smaller single time step of $\Delta t \le \SI{2}{\pico\second}$ for both (see \cref{sapp:vv}).

\Cref{fig:rel_time} shows the characteristic time scales for the dipole moment of a particle for the parameters used for the results in this work, see \cref{sec:results}.
These characteristic time scales separate the regimes by their dominant processes. On time scales longer than both relaxation times, Brownian and \neel, the particles appear superparamagnetic. In the superparamagnetic regime, the random thermal fluctuations reverse the magnetic moment so frequently that, averaged over an interval $\tau$ exceeding either relaxation time, the particles carry no net magnetization. For $\tau_\text{N} < \tau < \tau_\text{B}$ the particle cannot mechanically rotate to relax, but thermal fluctuations still flip the magnetization internally. For $\tau_\text{B} < \tau < \tau_\text{N}$ the moment is magnetically blocked and remains strongly coupled to the easy axis, approximating a rigid dipole, whereas the mechanical Brownian rotation of the particle still averages the magnetization to zero over the interval $\tau$. This allows the particle to behave superparamagnetically through at least one channel for $\tau > \tau_\text{eff}$.

Below the effective relaxation time the magnetic regime subdivides further. On the time scale $\tau_\text{eff} > \tau > \tau_\perp^*$ the moment fluctuates within one of the two energy minima created by the uniaxial anisotropy (intrawell motion).
For $\tau_\perp^* > \tau > \tau_\text{L}$ precessional motion is the dominant process. On shorter time scales the magnetic moment is essentially frozen in place. The characteristic time scales converge towards the Debye time $\tau_\text{D}$ for low $\sigma$, where the moment rotates freely on the unit sphere.

\subsection{Dynamic susceptibility}\label{ssec:susc}
In zero field, the thermal fluctuations of the magnetization in equilibrium determine its linear response through the fluctuation–dissipation theorem. By analyzing the auto-correlation function of the magnetic moment, the dynamic susceptibility can be derived.

Magnetic susceptibility is of particular interest because, in the linear response regime, it directly gives the energy dissipation.

The longitudinal susceptibility $\chi_{\parallel}$ (relaxation along the easy axis) can be described by a simple Debye-like expression~\cite{shliomis_theory_1994,pyanzina_dynamic_2025}
\begin{equation} \label{eq:chi_par_debye}
    \chi_{\parallel}(\omega_H) = \frac{\chi_{\parallel}(0)}{1 - i \omega_H \tau_{\parallel}}\;,
\end{equation}
where $\omega_H$ is the frequency of the probing field and $\chi_{\parallel}(0)$ is the static longitudinal susceptibility
\begin{equation}\label{eq:chi_par0}
    \chi_{\parallel}(0) = \chi_L (1 + 2Q)\;.
\end{equation}
The parameter $Q$ is the order parameter describing the average alignment between the magnetic moment and the easy axis
\begin{equation}
	Q \equiv \left(3\langle (\bv{m} \cdot \bv{n})^2 \rangle - 1\right)/2 = \frac{3}{4} \frac{1}{\sigma} \Bigg[ \frac{\sqrt{\sigma}}{\text{Da}\big(\sqrt{\sigma}\big)} - 1 \Bigg] - \frac{1}{2}\;,
\end{equation}
where $\text{Da}$ is the Dawson function.

The Langevin susceptibility $\chi_L$ (static susceptibility of an ideal paramagnetic gas) is given by
\begin{equation}
    \chi_L = \frac{\myu (\vm \ms)^2 N}{3 V_\text{s} \kb T}\;,
\end{equation}
where $N$ is the number of particles and $V_\text{s}$ is sample volume.

For a mechanically fixed particle, the \neel relaxation time $\tau_\text{N}$ (see \cref{eq:neel}) proposed by Cregg \textit{et al.} \cite{cregg_approximate_1994} gives the longitudinal relaxation time $\tau_{\parallel}$, the time it takes (on average) for the magnetic moment to jump over the anisotropy barrier.
When the mechanical degrees of freedom are also present, allowing the particle to rotate, then the effective longitudinal relaxation time $\tau_{\parallel}$ is given by \cref{eq:rel_time}.

The transverse susceptibility is given by~\cite{Raikher1975}
\begin{equation} \label{eq:chi_perp}
    \chi_{\perp}(\omega_H) = \chi_{\perp}(0) \frac{\beta - i \omega_H \tau_{\perp}\delta}{\beta - \omega_H^2\tau^2_{\perp} - 2 i \omega_H \tau_{\perp}}\;,
\end{equation}
where the initial transverse susceptibility is $\chi_{\perp}(0) = \chi_L (1 - Q)$
and $\delta$ and $\beta$ are dimensionless parameters with a range of
\begin{equation}\label{eq:delta}
    \delta = \frac{2}{1 + \Lambda_b/\Lambda_a}, \:\:\: \frac{1}{2} \le \delta \le 1\;,
\end{equation}
\begin{equation}\label{eq:beta}
    \beta = 4 \frac{\Lambda_a \Lambda_b + \Delta}{(\Lambda_a + \Lambda_b)^2}, \:\: \frac{3}{4} \le \beta \le \frac{\alpha^2 + 1}{\alpha^2}\;,
\end{equation}
and the transverse relaxation time is characterized by
\begin{equation}
    \tau_{\perp} = \frac{2 \tau_\text{D}}{\Lambda_a + \Lambda_b}\;.
\end{equation}

The parameters $\Lambda_a$ and $\Lambda_b$ are eigenvalues of the ``effective field'' problem
\begin{equation}\label{eq:lambda_a}
    \Lambda_a = \frac{1}{2}\frac{2 + Q}{1 - Q}
\end{equation}
and
\begin{equation}
    \Lambda_b = \frac{1}{3}\left(\frac{2\sigma}{Q} + \sigma - 6\right)\;,
\end{equation}
and $\Delta$ controls the contribution of the precession to $\beta$, which itself controls the damping regime of the transverse mode. It can also be seen as the precession-to-damping ratio
\begin{equation}\label{eq:Delta}
    \Delta = \frac{\sigma}{\alpha^2}\left({\Lambda_a} - 1\right) = \frac{3\sigma}{2\alpha^2}\frac{  Q}{1 - Q}\;.
\end{equation}

The auto-correlation function corresponding to \cref{eq:chi_par_debye} is simply
\begin{equation}
    C_{\parallel}(t > 0) = e^{-t/\tau_{\parallel}}\;,
\end{equation}
while for \cref{eq:chi_perp} it is described by the following function
\begin{equation}
    C_{\perp}(t > 0) = \Psi(t, \tau_{\perp}, \beta, \delta)\;.
\end{equation}
The transverse auto-correlation kernel $\Psi \equiv \Psi(t, \tau_{\perp}, \beta, \delta)$ is given as
\begin{equation}
    \Psi = e^{-t/\tau_{\perp}}
    \begin{cases}
        1 + \left(1 - \delta \right) \frac{t}{\tau_{\perp}}, & \text{if}\:\:\: \beta = 1\\[2ex]
        \cos \Omega_{\perp} t +  \left(1 - \delta \right) \frac{\sin \Omega_{\perp} t}{\Omega_{\perp} \tau_{\perp}} , & \text{if}\:\:\: \beta > 1\\[2ex]
        \cosh \Omega_{\perp} t +  \left(1 - \delta \right) \frac{\sinh \Omega_{\perp} t}{\Omega_{\perp} \tau_{\perp}} , & \text{if}\:\:\: \beta < 1
    \end{cases}
\end{equation}
with the characteristic frequency of the transverse mode
\begin{equation}\label{eq:omega_trans}
    \Omega_{\perp} = \frac{1}{\tau_{\perp}}\sqrt{|\beta - 1|}\;.
\end{equation}
The inverse of this frequency is the transverse resonance time $\tau_\text{res}$ in \cref{eq:tau_res}.

The dynamic susceptibility for a system of uniaxial particles with a random and uniform distribution of easy axes at $H_0 = 0$ is the same in each direction and given by a weighted average
\begin{equation}\label{eq:rand_susc}
    \chi_{r}(\omega_H) = \frac{1}{3}\chi_{\parallel}(\omega_H) + \frac{2}{3}\chi_{\perp}(\omega_H)\;.
\end{equation}

Similarly, the auto-correlation function of the total magnetic moment is given by
\begin{equation}\label{eq:Cr}
    C_{r}(t) = \frac{1}{3}\frac{\chi_{\parallel}(0)}{\chi_r(0)} C_{\parallel}(t) + \frac{2}{3}\frac{\chi_{\perp}(0)}{\chi_r(0)} C_{\perp}(t)\;.
\end{equation}

We require the modified superposition of auto-correlation functions in order to also account for different processes influencing precession of the magnetic moment
\begin{equation}\label{eq:super_auto}
    C_{\perp}(t) = \sum_j  a_j \Psi(t, \tau_{j}, \beta_j, \delta_j)\;,
\end{equation}
with
\begin{equation}\label{eq:atb}
    a_j, \tau_j > 0\; \text{and} \; \beta_j > \frac{3}{4},
\end{equation}

The weight for the superposition of functions must respect $\sum_j a_j = 1$ and $1/2 \le \delta_j \le 1$.

Finally, the superposition of the transverse susceptibility is denoted as
\begin{equation}\label{eq:perp_susc}
    \frac{\chi_{\perp}(\omega_H)}{\chi_{\perp}(0)} = \sum_j a_j \frac{\beta_j - i \omega_H \tau_j \delta_j}{\beta_j - \omega_H^2 \tau^2_j - 2i\omega_H \tau_j}\;.
\end{equation}
The analytic solution for the transverse susceptibility in \cref{eq:chi_perp} was tested against numerical solutions of the \llg in Refs. \cite{kalmykov_transverse_1997} and \cite{garcia-palacios_langevin-dynamics_1998}. Reference \cite{garcia-palacios_langevin-dynamics_1998} focused only on the low-frequency behavior, while Ref. \cite{kalmykov_transverse_1997} explored a full frequency range. Both works showed that in general \cref{eq:chi_perp} is only accurate for small ($\sigma \ll 1$) and large ($\sigma \gg 1$) anisotropy parameters, but predicts a somewhat incorrect (too narrow) shape of the FMR line at $\sigma \sim 1$ (see Figs. 3 and 4 in \cite{kalmykov_transverse_1997}).

Furthermore, \cref{eq:chi_perp} has several characteristic time scales ($\tau_{\perp}$, $\tau_{\perp}(2-\delta)/\beta$, $1/\Omega_{\perp}$), and none of them individually defines the FMR frequency (i.e., the position of the $\chi''_{\perp}(\omega_H)$ maximum).

Some processes like DDI can also lead to a shift in longitudinal relaxation (\neel or Brownian), which then also requires fitting. This leads to a multi-exponential split of the fitting function. In conclusion, the dynamic susceptibility is written as
\begin{align}\label{eq:dyn_susc}
    \frac{\chi(\omega_H)}{\chi(0)} ={}& \sum_k \frac{c_k}{1 - i \omega_H \tau_k} \nonumber\\
    &+ \sum_j a_j \frac{\beta_j - i \omega_H \tau_j \delta_j}{\beta_j - \omega_H^2 \tau^2_j - 2i\omega_H \tau_j}\;,
\end{align}
with weights $\sum_k c_k + \sum_j a_j = 1$ and $c_k, a_j > 0$.

The dynamic susceptibility of the magnetic moment of a particle is an indicator for the heating capability per particle and cycle in the linear response regime
\begin{equation}
    E_\text{tot} = \frac{\pi \myu \chi'' \vm H_0^2}{\phi}\;, \label{eq:etot_lrt}
\end{equation}
where $\chi''$ is the sample's absolute volume susceptibility, $H_0$ is the amplitude of a weak drive field and $\phi$ is the volume fraction.

\section{Results}\label{sec:results}
Unless indicated otherwise, the simulations in this section use a parameter set similar to magnetite. They have a saturation magnetization $\ms \approx \SI{400}{\kilo\ampere\per\meter}$, a uniaxial anisotropy constant $\ku = \SI{10}{\kilo\joule\per\cubic\meter}$, and a Gilbert damping parameter $\alpha = 0.08$.
The particles are identical monodisperse hard spheres with a diameter of \SI{18}{\nano\meter} and no additional steric layer, and a mass density of $\rho = \SI{5170}{\kilo\gram\per\cubic\meter}$. The temperature is constant $T = \SI{310}{\kelvin}$ (body temperature), as in the low-frequency maps of the Supplemental Material~\cref{fig:PSP}. The dynamic viscosity of the surrounding fluid is $\eta = \SI{0.695}{\milli\pascal\second}$ based on the fit of \cite{tec-science_viscosity_2020}, within \SI{0.3}{\percent} of the viscosity of water at \SI{310}{\kelvin}~\cite{huber_new_2009}.
These material parameters yield the characteristic quantities, such as the reduced anisotropy barrier $\sigma \approx 7.1$, the interaction parameter $\lambda = 6$, and the Debye time for the rotational diffusion of the dipole moment $\tau_\text{D} \approx \SI{10}{\nano\second}$. The time scales of rotational diffusion of the dipole moment $\tau_\text{D}$ and of the particle itself $\tau_\text{B}$ are well separated, differing by a factor of $\tau_\text{B}/\tau_\text{D} = 146$.
\Cref{sec:drive} focuses on driving fields with variable frequency, mostly at an amplitude of $H_0 = 0.5\h{ani}$.
The simulations were typically conducted with 125 particles in a simulation box with periodic boundaries for up to 10 random seeds to average over. The volume fraction of the particles in the simulation box is $\phi = 0.1$. The particles are free to move around and rotate.
This is the reference parameter set and any deviations from these simulation parameters will be noted.

\subsection{Zero-field response}\label{ssec:res_susc}
With numerical simulations the full spectrum with both peaks, including the crossover region in which the branches overlap, can be resolved. These two peaks correlate to $\tau_\text{eff}$ and $\tau_\text{res}$ in \cref{eq:rel_time,eq:tau_res}, also shown in \cref{fig:rel_time}.

\begin{figure}[htbp]
	\centering
    \includegraphics[width=\linewidth]{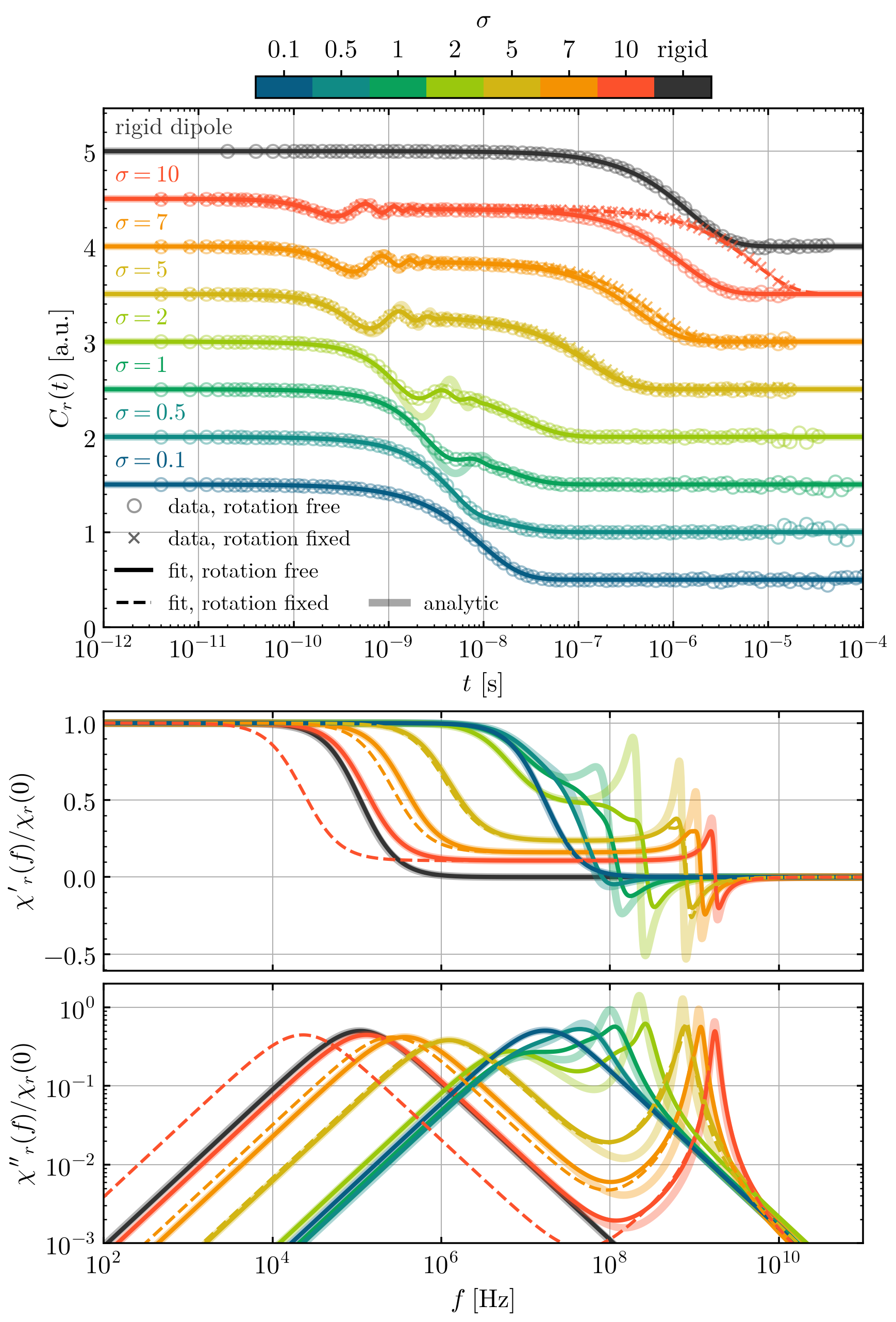}
	\caption[dynamic susceptibility]{The auto-correlation (upper plot, arbitrary scaled for clarity) and dynamic susceptibility (real part plotted in the middle, imaginary part at the bottom) for non-interacting particles, $\sigma = 0.1$ to $10$ and the rigid dipole approximation. The fits (continuous saturated thin lines for free rotating particles and dashed lines for the fixed particles) are calculated from the auto-correlation data (shown as circles for free rotating particles and as crosses for fixed particles) and compared to the analytic solution (thick transparent lines).}
	\label{fig:dyn_susc}
\end{figure}

\subsubsection{Dynamic susceptibility without interactions}
Due to the limitations of the theory noted in \cite{kalmykov_transverse_1997,garcia-palacios_langevin-dynamics_1998}, it is best to fit the auto-correlation function of the particle's macrospin in \cref{eq:Cr} to determine $a_j$, $\tau_j$, $\beta_j$, and $\delta_j$ using the parameter range provided by \cref{eq:atb,eq:beta,eq:delta} instead of the true analytic solution.
For \cref{fig:dyn_susc} these parameters are fitted for two dominant transverse modes around the magnetic resonance and omit less significant ones. The reduced anisotropy barrier $\sigma$ is varied through $\ku$ to determine how the anisotropy affects the response of the magnetic moment.
The analytical solution agrees with the fit for small $\sigma = 0.1$ and large $\sigma \geq 7$, while in the intermediate range it overestimates the oscillations in the auto-correlation. At the high $\sigma$ values the resonance frequency $f_{\text{res}} = 1/(2\pi\tau_{\text{res}})$ matches the measured high-frequency peak within \SI{5.5}{\percent}, although the fitted peak is less pronounced.
The mode is underdamped only for $\sigma \gtrsim \sqrt{5}\,\alpha \approx 0.18$, whereas the two peaks become resolvable only for $\sigma \gtrsim 2$. The visibility threshold is set by the depth of the valley between the two peaks rather than by the damping crossover.
The relaxation time $\tau_\perp$ associated with the linewidth of the resonance approximates $\tau_\text{D}/\sigma$ at large $\sigma$, which is precisely the precession damping time of \cref{eq:t0}.

The time related to the precessional motion $\tau_{\text{res}}$ in \cref{eq:tau_res} is comparatively short, such that mutual influence with mechanical motion can be neglected and it can be assumed that the two processes work independently.
In fact we could not find any meaningful difference in the precession with a fixed or free rotation (see \cref{fig:dyn_susc}).
For a freely suspended particle the magnetomechanical coupling shifts the resonance by about $\omega_c = \ms\vm/(\gamma I)$~\cite{keshtgar_magnetomechanical_2017}, which is about \SI{2}{\mega\hertz} here, and the low-frequency magnetomechanical modes are overdamped by the fluid, because $\tau_\text{J}$ is much shorter than $1/\omega_c$.
The behavior of the dipole moment for free rotating particles and mechanically fixed particles only start to differ for $\sigma \geq 5$. Due to the frozen mechanical rotation the particle can only relax via the \neel relaxation which at these $\sigma$ has become much slower than the Brownian relaxation (see \cref{fig:rel_time}), which does not depend on the magnetic anisotropy.
At $\sigma = 10$ the Brownian relaxation dominates and the particles behave similar to the rigid dipole model.

\subsubsection{Agglomeration}\label{ssec:inter}
The non-interacting baseline is established, so in this section particle interactions are introduced to the simulations. Following the interaction potentials in \cref{sec:p_inter}, the particles are approximately hard spheres and only attract each other via DDI, where strong DDI can lead to clustering. This agglomeration is determined by the interaction parameter $\lambda$ of \cref{eq:lambda}, which we vary through $\ms$ while the particle size and anisotropy $\ku$ stay fixed, in order to keep the Brownian relaxation time consistent between different simulations and isolate any effects related to it.

\begin{figure}[htbp]
	\centering
	\includegraphics[width=1\linewidth]{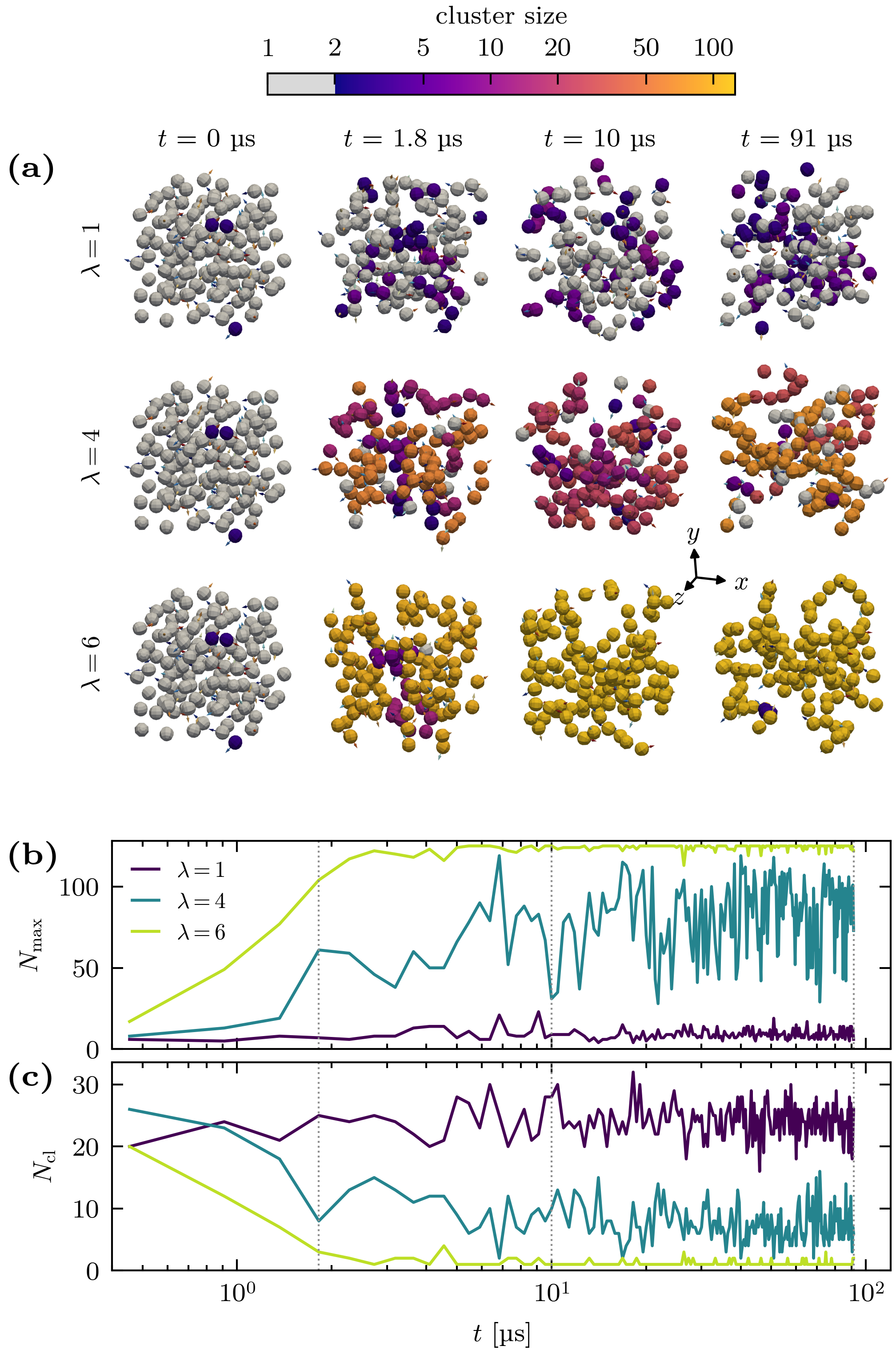}
	\caption[Agglomeration snapshots]{Agglomeration of 125 MNPs over time, starting from the same initial state, for $\sigma = 7.1$ and different interaction parameters $\lambda$, varied by changing $\ms$. The snapshots on the top (a) show the periodic simulation box at different points in time with the particles color coded according to the cluster size they belong to.
    Because of periodic boundaries the clusters can continue across the box boundaries.
    The bottom plots show the evolution of the largest cluster (b) and the number of clusters over time (c) with dotted vertical lines indicating the time stamps of the snapshots above.\label{fig:snap}}
\end{figure}

\Cref{fig:snap} highlights the cluster formation for different interaction parameters $\lambda$. The initial particle positions are identical across the simulations for 3 different random seeds and interaction parameters, but are allowed a short initial relaxation phase.
Each run is simulated for $\SI{100}{\micro\second}$.
Clusters are defined by the distance between the centers of particles being closer than 1.3 times their contact distance $r_{ij} < 2.6 a_\text{h}$ and their dipolar pair energy is negative \cite{ronti_free_2017}.
The contact distance is the hydrodynamic diameter $2^{1/6}\sigma_\text{LJ}$.
Because the WCA potential is purely repulsive, any clustering is a result of DDI only.
For the box used here and $\lambda = 6$, the dipole field at the cutoff distance of half the box length is about \SI{1}{\percent} of the anisotropy field and the pair energy about $0.15\,\kb T$.

The stronger the interaction parameter $\lambda$ the faster the agglomeration.
For $\lambda = 1$ the particles never form stable links and stay mostly dispersed, only briefly forming loosely connected small clusters with less than 10 members. Longer chains can form under $\lambda = 4$, the on-set of agglomeration~\cite{weis_chain_1993}, where the chains are still susceptible to the thermal fluctuations and continuously break and reform as can be seen in the time evolution plots of \cref{fig:snap}.
At $\lambda = 6$ all particles quickly form one large single network within about \SI{2}{\micro\second} that persists against thermal fluctuations.
The following simulations with interactions start from an agglomerated initial configuration that formed without any applied field, only through DDI.

It has been proposed that agglomeration is likely only once the \neel relaxation time exceeds the Brownian and diffusion times~\cite{serantes_nanoparticle_2021}, when the particles are no longer superparamagnetic on these time scales. However, for mobile particles the equilibrium structure does not depend on the anisotropy~\cite{durhuus_dipolar_2026}, and we observe agglomeration already at $\lambda = 4$, although the \neel time $\tau_\text{N} = \SI{0.55}{\micro\second}$ is shorter than the Brownian relaxation time $\tau_\text{B} = \SI{1.49}{\micro\second}$ and far below the diffusion time $\tau_\text{diff} = \SI{36}{\micro\second}$. The DDI further slows down the \neel relaxation for agglomerated particles (see \cref{fig:sr_interacting}). Superparamagnetism therefore does not prevent agglomeration.

Due to the size of the periodic simulation box, diffusion is less of a factor in the results presented here. Hydrodynamic interactions are not taken into account. They would just slow agglomeration and Brownian rotation without changing the equilibrium structures, but do not affect the high-frequency results of the later sections were particles barely move.

\subsubsection{Switching rate for interacting particles}
The switching rate $\nu = 1/(2 \tau_\text{N})$ (see \cref{eq:neel}) further highlights the effect of the interaction parameter $\lambda$ on the \neel relaxation.
We define the reference $\lambda$ values at \SI{310}{\kelvin} and then sweep the temperature as $\ms$ is kept constant.
A particle counts as switched when $\bv{m} \cdot \bv{n}$ passes from above $+0.5$ to below $-0.5$ or the reverse, and $\nu$ is the maximum-likelihood rate of the first switch, with particles that never switched counted with the full runtime.
Each simulation with interacting particles starts from the same agglomerated configuration per $\lambda$ value, taken from the runs of \cref{fig:snap}, with positions and easy axes then kept fixed. The simulations run for \SIrange{2}{30}{\micro\second} and are repeated ten times with different random number seeds to get good statistical results.

\begin{figure}
    \centering
    \includegraphics[width=1\linewidth]{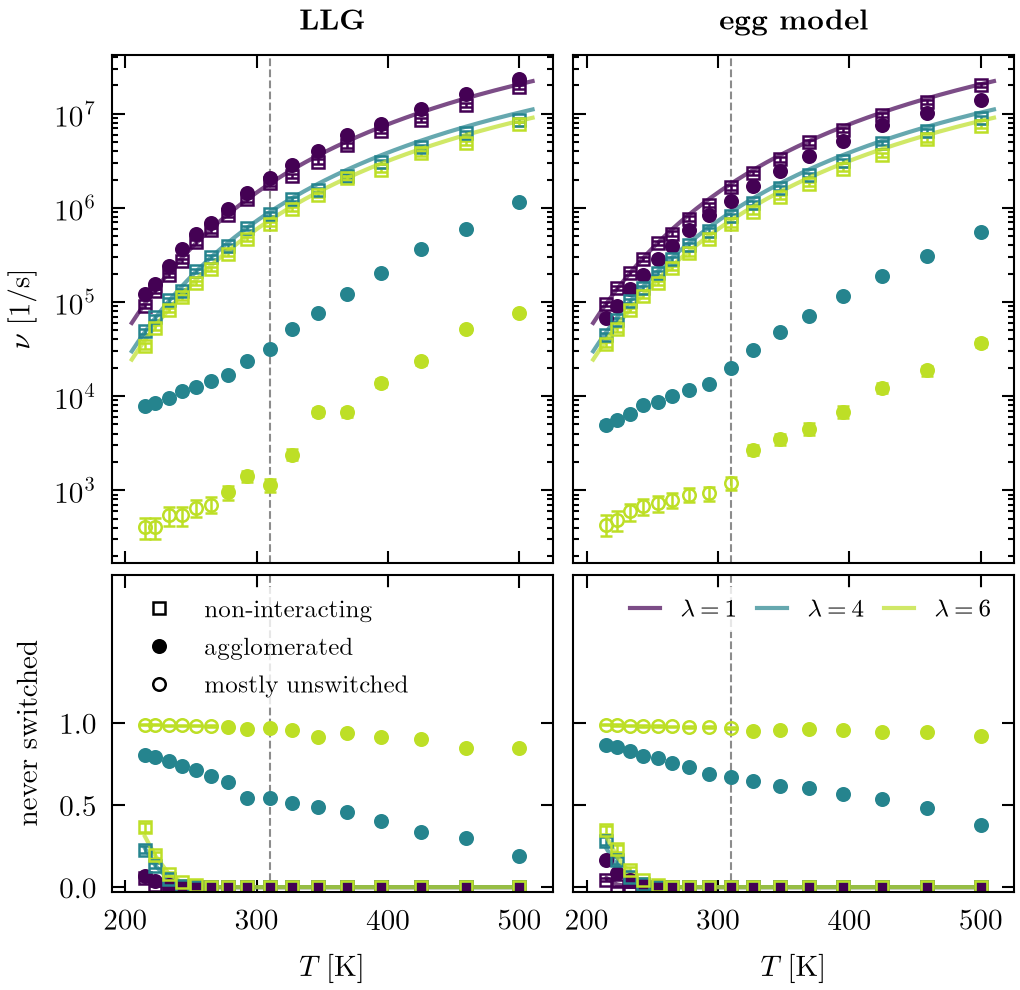}
    \caption{Comparing the \neel relaxation for the coupled \llg model and the \egg for agglomerated and interacting but mechanically fixed particles. In the top row of plots, the switching rate for fixed MNPs at different temperatures and different interaction parameters $\lambda(\SI{310}{\kelvin})$. The non-interacting values are also included for comparison. The analytical solution $\nu = 1/(2 \tau_\text{N})$ (see \cref{eq:neel}) is indicated by a line. The bottom plots show the fraction of particles that have not flipped their dipole. The open circular markers indicate the simulations, where too few particles have switched for a clear result. The vertical dashed line indicates $T = \SI{310}{\kelvin}$.}
    \label{fig:sr_interacting}
\end{figure}

\Cref{fig:sr_interacting} shows the magnetic relaxation of the macrospins of a system for the coupled \llg model and the \egg~\cite{shliomis_theory_1994} (see \cref{sapp:egg}), a model similar to the coupled \llg model but which omits precession, mass inertia and the Barnett and Einstein--de Haas effects in favor of faster computation times.
The rotation and translation in the simulations was turned off for these particles, thus the only relaxation process in these simulations is the internal magnetic relaxation.
The Supplemental Material has more results for verifying the implementation of the \llg, see \cref{fig:switching_rate}.

The switching rate in \cref{fig:sr_interacting} shows that for agglomerated particles the coupled \llg model switches only about $1.6$ to $2$ times more often than the \egg for increasing $\lambda$, while without interactions both models agree.
Neighboring particles and the precession of magnetization make switching more likely to occur for weak interaction parameters \cite{jonsson_relaxation_2001}.
For increasing $\lambda$ the switching is then drastically reduced by the DDI, by almost one order of magnitude for $\lambda = 4$ and over two orders of magnitude for $\lambda = 6$.

The two plots at the bottom show the fraction of particles that have not flipped their dipole during a run.
At low temperature, the switching events become rare and hard to fit correctly during a run. For $\lambda = 6$ between \SI{84}{\percent} and \SI{99}{\percent} of interacting agglomerated dipoles never switch in the simulations and the particles that do switch are located such that the dipolar fields of their neighbors are well compensated for by each other. For non-interacting particles the fraction follows $\exp (-\nu \; t_\text{tot})$ with the run time $t_\text{tot}$.

\subsubsection{Dynamic susceptibility with interactions}
DDI can affect not only the \neel relaxation but also the Brownian relaxation and the magnetic resonance. With an increasing interaction parameter $\lambda$ particles form dimers, chains and larger structures. 
\begin{figure*}
    \centering
    \includegraphics[width=1\textwidth]{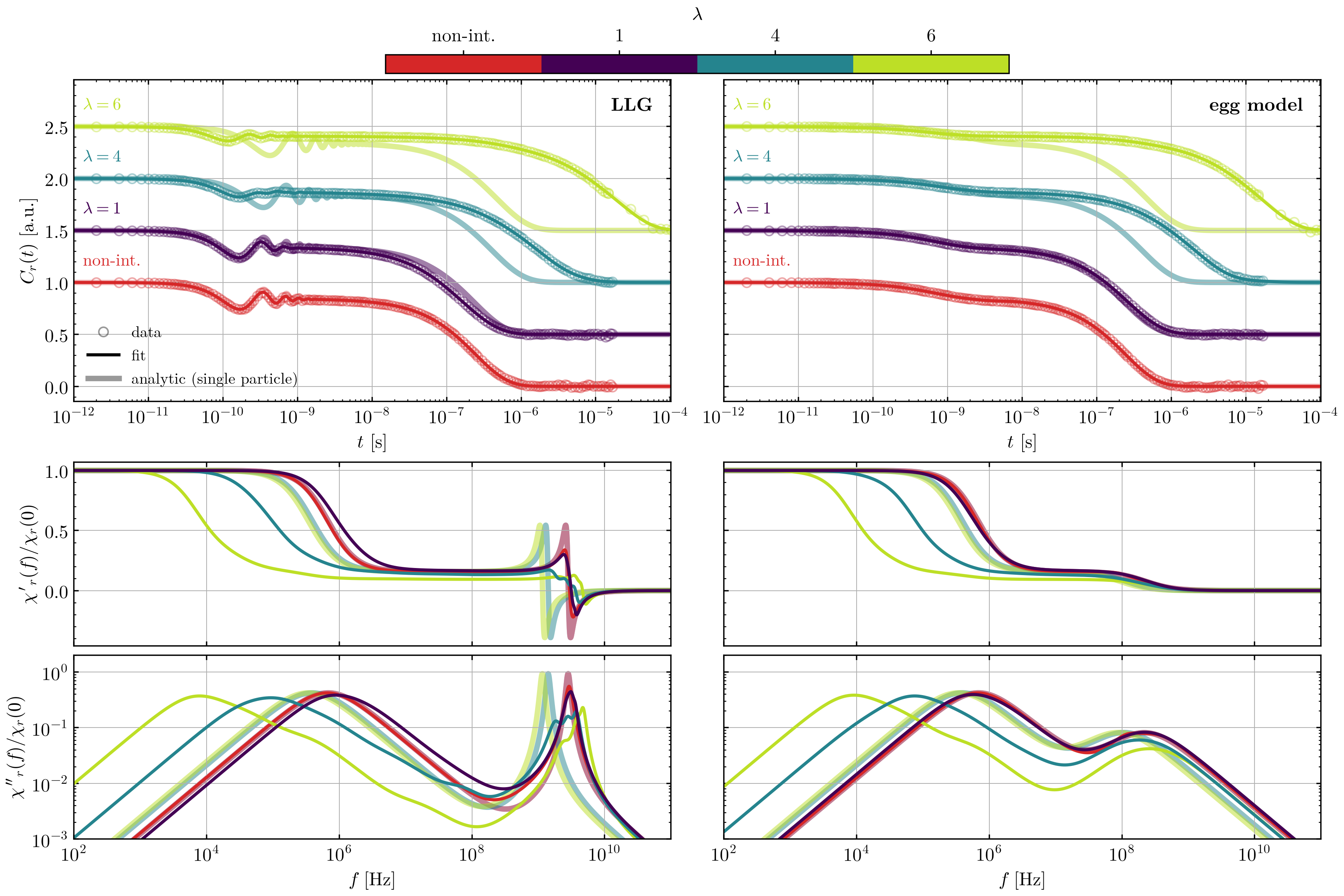}
    \caption{Comparing the auto-correlation and dynamic susceptibility of a magnetic dipole for the coupled \llg model (left) and the \egg (right) for interacting particles with different interaction parameters $\lambda$ at zero field. The upper row of plots fits (thin solid lines) the auto-correlation data of the magnetic moment (ring markers) to calculate the real (middle row) and imaginary part (bottom row) of the dynamic susceptibility. The analytic solution for non-interacting particles with the respective $\lambda$ value is shown as thick translucent lines (see \cref{eq:rand_susc}).}
    \label{fig:dyn_susc_comp}
\end{figure*}
\Cref{fig:dyn_susc_comp} shows how the zero field response changes with the interaction parameter $\lambda$ at constant $\sigma \approx 7.1$.
At this $\sigma$ value the single particle response transitions from \neel to Brownian relaxation (see \cref{fig:rel_time}).
At $\lambda = 1$ the difference to the non-interacting data is small for the high frequency peak at the magnetic resonance. However, the slow relaxation is sped up by the weak interactions with neighboring dipoles, that facilitate longitudinal relaxation. It is the same effect as in the switching rate (see \cref{fig:sr_interacting}). We increase $\lambda$ by increasing the saturation magnetization, which also shifts $\tau_\text{D}$ in proportion to $\ms$. Furthermore, DDI strengthen the bonds between particles and make it harder for them to move. The interacting particles stabilize each other, which shifts the mechanical Brownian relaxation to even lower frequencies, while also increasing the effective field for the precession which shifts the resonance peak to higher frequencies. Furthermore, the high frequency peak is split as different parts of the cluster have different resonance because of how tightly the particles are packed and interacting \cite{li_microwave_2024}.
The \egg does not have high frequency processes, but shows the intrawell relaxation as a second Debye-like peak at $\tau_\perp^*$ (see \cref{eq:tperp}) for non-interacting particles and at shorter times with increasing $\lambda$, as the DDI stiffens the energy minimum. Its magnetic relaxation in the auto-correlation is a simple envelope of the precessional motion of the results of the coupled \llg model.

The fits are achieved by multi-exponent splitting (see \cref{eq:dyn_susc}), because the transverse precession and the longitudinal relaxation time shift both with the increasing DDI. The number of necessary exponential functions for the fit are selected via the Bayesian information criterion, which gives us 2, 4 and 3 terms for $\lambda = 1$, $4$ and $6$ respectively. These fits follow the auto-correlation with a root mean square residual of at most $0.007$ for the coupled \llg model and $0.005$ for the \egg.

\subsection{Field-driven effects}\label{sec:drive}
The previous results show interacting particles at zero field. This section discusses how the behavior of particles changes under an applied external AC field from the MHz to the GHz range. It further highlights the effect of precession and resonance physics for microwave heating that the \egg omits.

\subsubsection{Cascading dipole moments in a chain}\label{sssec:casc}
\begin{figure}[htbp]
    \centering
    \includegraphics[width=1\linewidth]{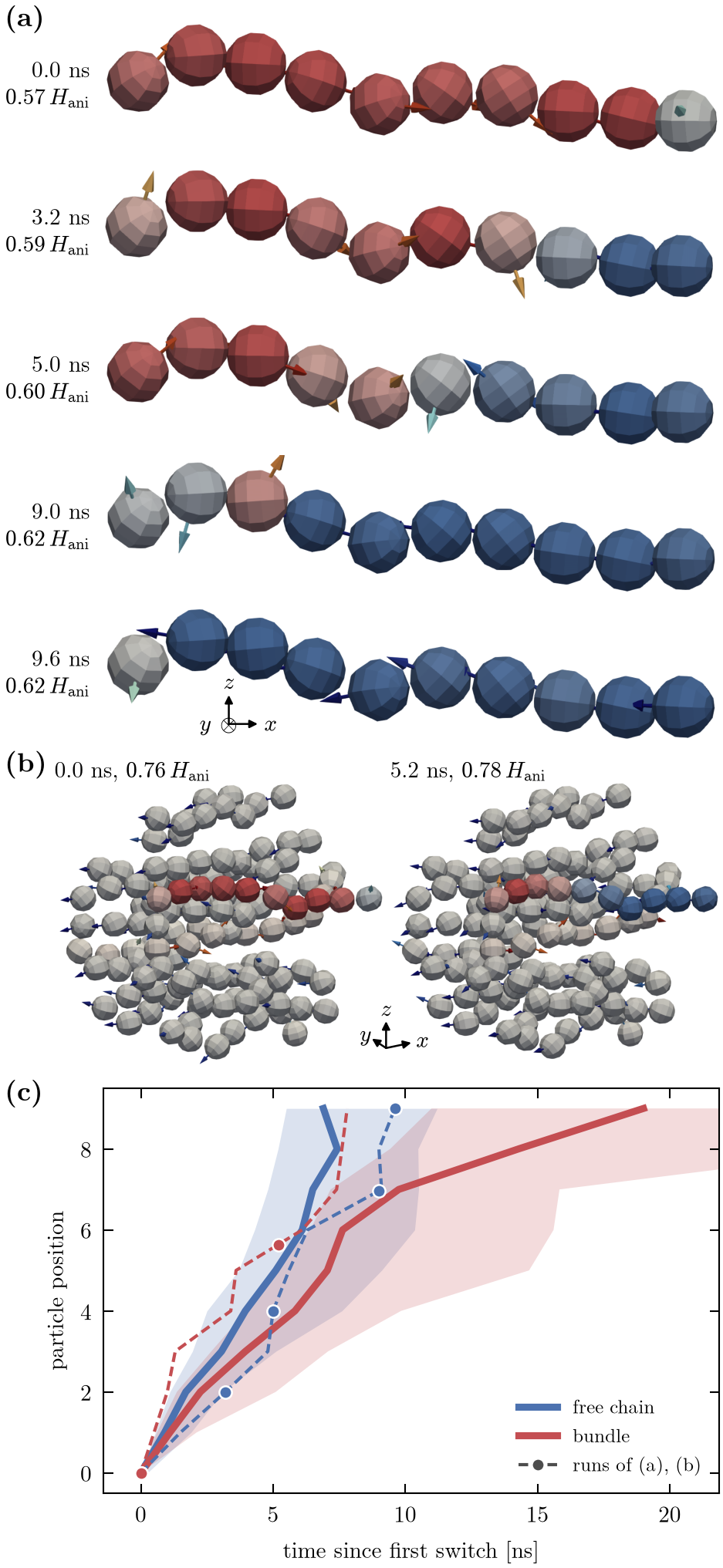}
    \caption{The field driven reversal of the magnetization in a chain leads to cascading dipoles. The color indicates the orientation of the dipole in negative (blue) and positive (red) x-values. The snapshots in (a) show a free chain of 10 particles at different points in time. The snapshots in (b) highlight a chain in a bundle of 125 particles, that were initially randomly distributed. Plot (c) shows the switching time of the dipoles in a segment against the distance from the nearer segment end. The interquartile range for free chain and bundle is also shown as light shading.
    All simulations were performed at $\lambda = 6$, a field amplitude of $\myu H_0 = \myu \h{ani} \approx \SI{50}{\milli\tesla}$ and frequency $f = \SI{1}{\mega\hertz}$ with open boundaries for the simulation box.}
    \label{fig:casc}
\end{figure}

Chains of MNPs start to form around $\lambda \approx 4$~\cite{weis_chain_1993}, but they are susceptible to thermal fluctuations breaking and reforming the chains.
An external DC field can help form and stabilize longer chains along the field direction.
When applying an oscillating field, the chains will behave as one large particle at frequencies well below the Brownian relaxation rate $1/\tau_\text{B}$ of the chain. With a frequency much higher than the critical frequency $f_\text{crit}$ of a single particle (see \cref{eq:fcrit} in the Supplemental Material), the field induces a reversal of the magnetization of the dipoles faster than the chain can fall apart and the structure persists. The particles in \cref{fig:casc}(a) were initially arranged in a straight line to facilitate chain formation and better observe the switching behavior.
In these runs the simulation box is open, but diffusion is controlled by the applied field and large interaction parameter $\lambda$. The selected results show particles with $\lambda = 6$, where the effect is more pronounced than at $\lambda = 4$ where the chains are on average shorter and switch earlier and at lower field strengths.

The DDI increase the remanence of the chain and the switching cascades through the chain~\cite{bui_magnetodynamics_2025} as the field ramps up into the opposite direction. The particles at the ends of the chain flip their magnetization first, as they only have one neighbor to stabilize them, then follows a quick cascade of flipping events until the entire chain has flipped its magnetization. Which end of the chain flips first or if both ends flip before all particles in the chain depends on the exact position, orientation and structure of the chain.
Particles inside of a chain bundle on average start switching earlier and at a lower field strength than in a free chain (median $0.5\, \h{ani}$ against $0.61\, \h{ani}$), because neighboring particles add a transverse field component that reduces the switching field. The chain highlighted for the bundle in \cref{fig:casc} switches later than the median and is not representative of the lower switching field. The cascade propagates slower in the bundle than in a free chain (see \cref{fig:casc}~(c)).
During the switching, the chains are prone to fall apart, but quickly rearrange along the field axis.
At this frequency the \egg has a similar kind of switching front, but it starts on average at a higher field ($0.63\, \h{ani}$ against $0.47\, \h{ani}$) and runs more than three times slower.

\subsubsection{The effect of particle interactions on the energy dissipation}
\begin{figure}
    \centering
    \includegraphics[width=1\linewidth]{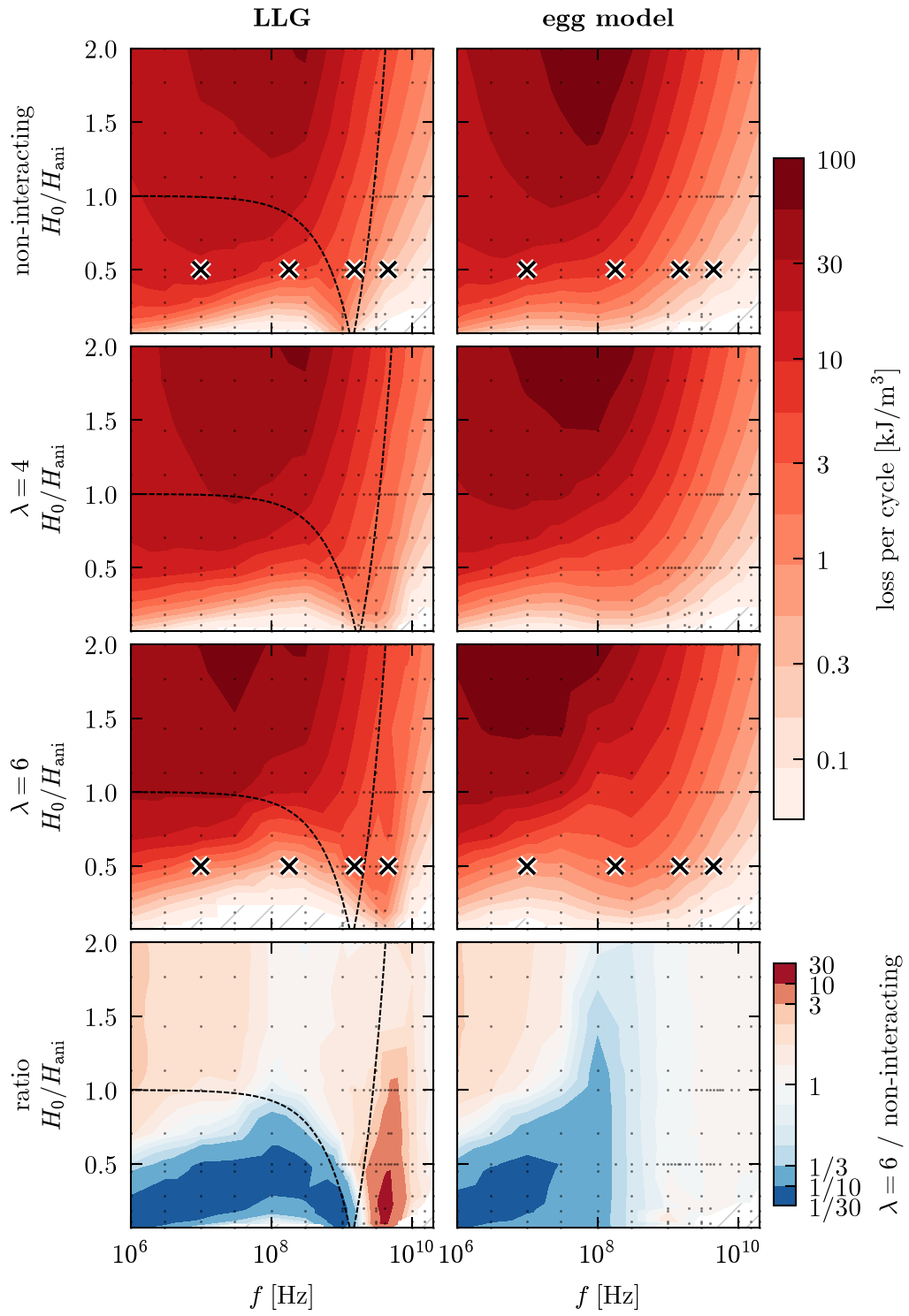}
    \caption{The energy losses per cycle and magnetic volume $E_\text{tot}/\vm$ for the coupled \llg model (left) and the \egg (right) without interactions (top), with interactions at $\lambda = 4$ (second row) and $\lambda = 6$ (third row), and the ratio of the $\lambda = 6$ losses to the non-interacting ones (bottom) to highlight the regions of performance gain and loss. The field amplitude $H_0$ is given relative to $\h{ani}$ of each $\lambda$, and the non-interacting row uses the parameters of $\lambda = 6$. Hatched cells lie below the noise floor of \SI{0.022}{\kilo\joule\per\cubic\meter}. In the ratio row a cell with one unresolved loss is colored at its bound. The crosses in the top and third rows mark the hysteresis loops shown in \cref{fig:hyst_interacting}. The dashed black line indicates the single-particle ferromagnetic resonance depending on the applied field.}
    \label{fig:psp_ratio}
\end{figure}

In order to understand the impact of the high-frequency terms on the energy losses, a parameter sweep for the field amplitude and frequency is performed (see \cref{fig:psp_ratio}), between $0.07$ and $2\, \h{ani}$ (\SI{2.8}{\kilo\ampere\per\meter} to \SI{79.4}{\kilo\ampere\per\meter} at $\lambda = 6$) and \SI{1}{\mega\hertz} to \SI{20}{\giga\hertz} respectfully.

The energy dissipated per cycle is given by the area of the hysteresis loops
\begin{equation}\label{eq:etot_loop}
	E_\text{tot} = -\myu \vm \oint_c \boldsymbol{M} \; \text{d}\bh{zee} \;,
\end{equation}
where $\boldsymbol{M} = \boldsymbol{m} \ms$.
The results presented in this work are evaluated per particle and averaged over the ensemble, with the integral taken over one field period $c$ and averaged over the cycles after the initial transient, when the magnetization follows a stable periodic response. Averaging over $N$ particles gives system losses, and stochastic fluctuations diminish as $N$ grows. Losses from translational friction are negligible for the systems studied here.
For the smallest amplitudes shown $H = 0.07\,\h{ani}$ and without interactions, the loss per cycle reduces to the linear-response result in \cref{eq:etot_lrt}, which links the energy losses to the zero-field susceptibility in \cref{ssec:res_susc}.
The homogeneous external magnetic field applies no net force on a particle, so only the DDI move the particles, and their displacement per cycle is negligible in the \si{\mega\hertz} to \si{\giga\hertz} range.

We report the losses per magnetic volume $E_\text{tot}/\vm$ in \si{\kilo\joule\per\cubic\meter}.
Although the particles are free to move and rotate the dissipated energy is almost entirely due to magnetic dissipation, as the frequencies here are far above the Brownian relaxation rate $1/\tau_\text{B}$. For an in-depth analysis of splitting the energy contributions at lower frequencies, we refer the reader to the supplemental material and Ref.~\cite{helbig_self-consistent_2023}.

In general for non-interacting particles in both models, the dissipated energy per cycle increases with field amplitude and with frequency up to a switching maximum, where a full reversal of the moment just fits into half a field period.
But at higher frequencies, the field changes too fast for the dipole moment to reverse, so the switching maximum shifts to higher frequencies with increasing field amplitude.
At low amplitudes ($H_0 \lesssim 0.3 \h{ani}$), the coupled \llg model shows a second increase near \SI{1}{\giga\hertz}, close to the single-particle resonance at \SI{1.39}{\giga\hertz}, which the \egg lacks.

With interactions, particles in a chain increase the effective field along their axis. This increases the coercive field making the particles harder to reverse their magnetization and thus suppressing the energy dissipation at lower field strengths.
However, for a field that is sufficiently strong to induce magnetization reversal in the chain, the interactions increase remanence which together with the larger coercive field increase the overall hysteresis area.
This leads to generally larger hysteresis losses for interacting particle systems in both models for larger amplitudes, but shifts the maximum loss peak (indicated as the darkest areas in \cref{fig:psp_ratio}) to lower frequencies.
This effect is further amplified by choosing larger interaction parameters, as the $\lambda = 4$ and $\lambda = 6$ rows of \cref{fig:psp_ratio} show.

When approaching the magnetic resonance of the particle or the resonance of the chain the field can be significantly lowered and still increase the heating mechanism. At $\lambda = 6$ the high-frequency loss maximum stays near the single-particle resonance of \SI{1.39}{\giga\hertz}, and the interactions add a second maximum at about \SI{4.5}{\giga\hertz}, about three times higher in frequency.

Resonance is absent in the \egg, so interactions increase its losses only at strong fields and lower frequencies.
Without interactions the \egg has no clear second loss peak, but flattens around \SI{100}{\mega\hertz} as expected for $\tau_\perp^*$. With interactions a weaker second peak appears at the intrawell relaxation of the network around \SI{300}{\mega\hertz}, as the DDI stiffen the energy minimum (see \cref{fig:dyn_susc_comp}). This results in larger losses for the interacting \egg than the coupled \llg model at weak fields around this peak.

The next section shows hysteresis loops at $H_0 = 0.5 \h{ani}$ for four frequencies close to these features.

\subsubsection{High frequency hysteresis loops with interacting particles}\label{ssec:loops}
\begin{figure}[htbp]
    \centering
    \includegraphics[width=1\linewidth]{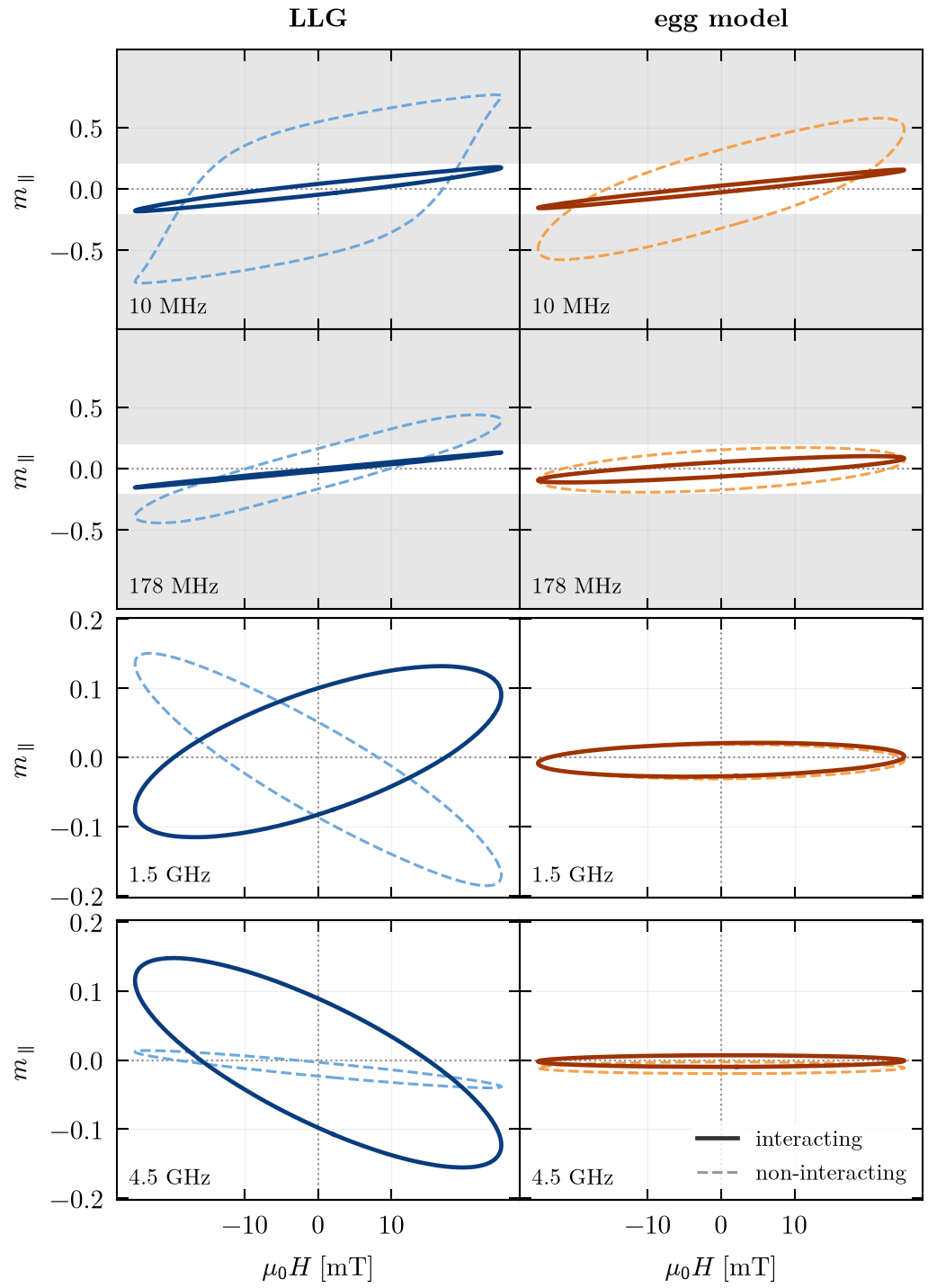}
    \caption{Hysteresis loops for the coupled \llg model and the \egg at $\lambda = 6$ and $H_0 = 0.5\,\h{ani}$ at \SI{10}{\mega\hertz}, \SI{178}{\mega\hertz} where the interacting loop of the \egg increases again, at \SI{1.5}{\giga\hertz} at the main loss maximum just above the single-particle resonance, and at \SI{4.5}{\giga\hertz} at the second loss maximum of the interacting coupled \llg model (\cref{fig:psp_ratio}). The light dashed curves are the non-interacting baseline that was also used in \cref{fig:psp_ratio}. The upper and lower two rows share one magnetization range respectively. The non-shaded area in the upper rows is the same range as in the plots of the lower rows. Each loop is the mean over nine start structures, averaged at equal drive phase over at least the last 70 cycles.}
    \label{fig:hyst_interacting}
\end{figure}

The hysteresis loops in \cref{fig:hyst_interacting} help to better understand the energy dissipation.

The hysteresis loops at \SI{10}{\mega\hertz} are more angular for the coupled \llg model because the precessional motion allows the dipole to explore more orientations around the effective field direction that facilitate the abrupt magnetization reversal.
The small vertical offset of the hysteresis loops is a finite-size effect of the frozen net moment of particles that do not switch.
The loops are still closed and their area remains constant over the averaged cycles, so the offset does not change the loss.

At \SI{178}{\mega\hertz} both networks stay intact. The coupled \llg model follows the field almost in phase while the \egg lags behind because the drive is close to its intrawell relaxation $\tau_\perp^*$, so the \egg loses about six times more energy per cycle.

The loops at \SI{1.5}{\giga\hertz} lie at the main loss maximum of the interacting system (\cref{fig:psp_ratio}), just above the single-particle resonance of \SI{1.39}{\giga\hertz}, near which the non-interacting simulations reach a second maximum at low field amplitudes $H_0 \lesssim 0.3 \h{ani}$.  The hysteresis loops above resonance start to tilt in the opposite way. As the field increases in one direction, the dipole points in the opposite direction. This is the same effect that leads to the negative susceptibility values in \cref{fig:dyn_susc}.
The interacting coupled \llg model opens its hysteresis loops again and shows the regular behavior, where the magnetization increases and decreases with the field, while the \egg loop stays as small as at \SI{10}{\mega\hertz}.

Two resonances act at different frequencies. Above the single-particle resonance, the precessing moments fragment the network, with the strongest fragmentation at about \SI{2}{\giga\hertz} (\cref{fig:hf}(b)). At $\lambda = 6$ the clusters re-form toward the second loss maximum at about \SI{4.5}{\giga\hertz}, where the collective precession of the chains opens the hysteresis loops again.
At \SI{4.5}{\giga\hertz} the interacting coupled \llg model loses about twice as much energy per cycle as at \SI{10}{\mega\hertz} and several times more than the non-interacting one (\cref{fig:psp_ratio}), while the \egg shows no difference. This is opposite to the behavior at \SI{10}{\mega\hertz}, where the interactions reduce the losses in both models.
It should be noted that at these frequencies the often used rigid dipole model shows almost no hysteresis, because it is bound to the Brownian relaxation only, whose loss $\chi''/\chi(0) \approx 1/(2\pi f \tau_\text{B})$ is about $10^{-4}$ or less in the GHz range.

\subsubsection{AC susceptibility}
\begin{figure}[hbtp]
	\centering
    \includegraphics[width=1\linewidth]{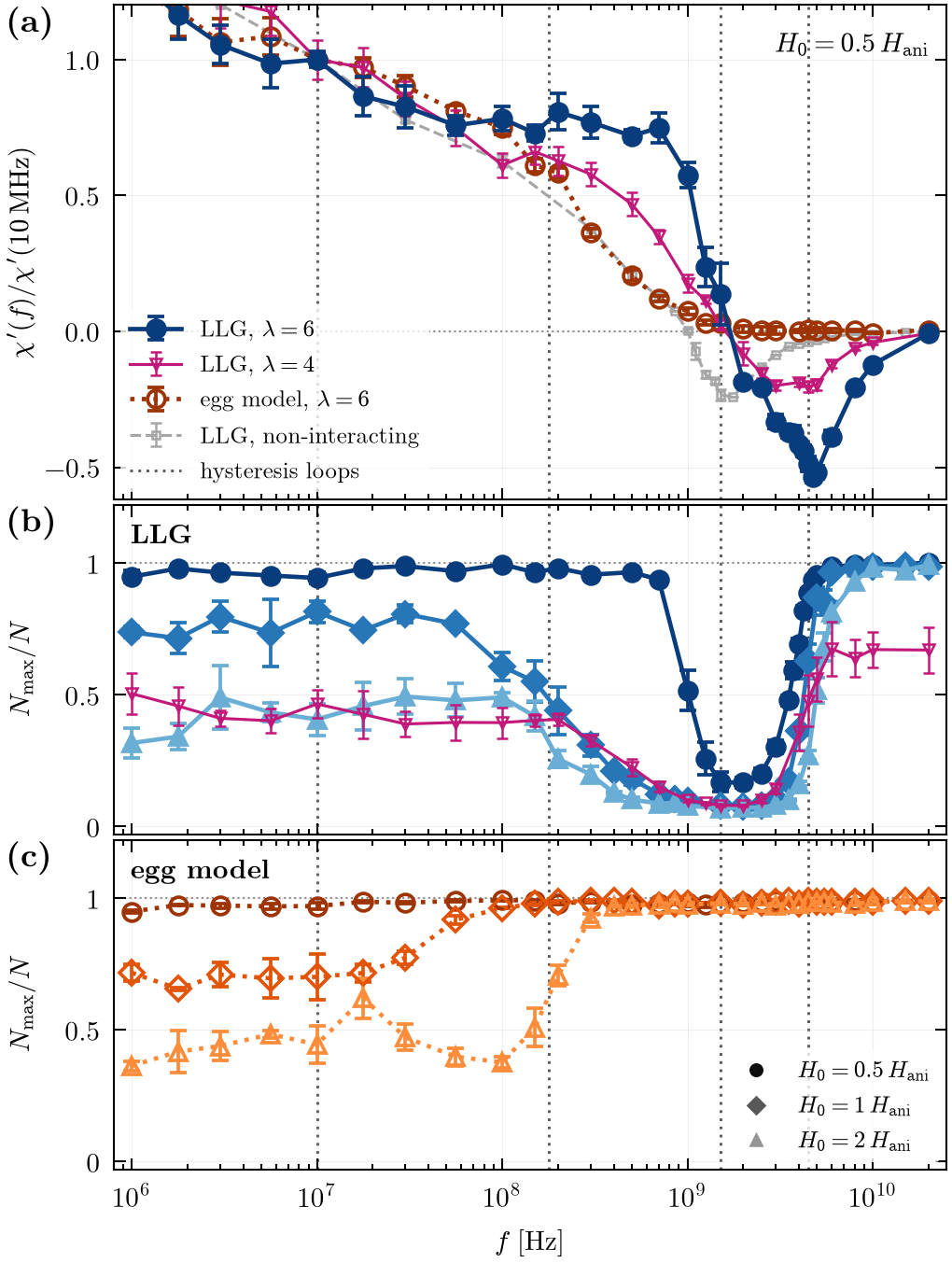}
	\caption[high-frequency-effects]{(a) Real part of the field driven susceptibility $\chi'(f)/\chi'(\SI{10}{\mega\hertz})$ at $H_0 = 0.5\,\h{ani}$ for the coupled \llg model at $\lambda = 6$ (dark blue, filled circles) and $\lambda = 4$ (magenta, open triangles) and for the \egg at $\lambda = 6$ (dark orange, open circles). The non-interacting coupled \llg model is shown for comparison (gray dashed line with open squares). (b, c) Largest cluster relative to all particles $N_\text{max}/N$ for the coupled \llg model (b, filled markers) and the \egg (c, open markers) at $\lambda = 6$ and $H_0 = 0.5\,\h{ani}$ (darkest, circles), $\h{ani}$ (diamonds) and $2\,\h{ani}$ (lightest, triangles). Panel (b) also shows $\lambda = 4$ at $H_0 = 0.5\,\h{ani}$ (open downward triangles). All interacting curves are averaged over at least three independently formed start structures. The cluster sizes are averaged after the start-up transient. Dotted vertical lines mark the frequencies of the hysteresis loops in \cref{fig:hyst_interacting}.}
	\label{fig:hf}
\end{figure}

The field driven magnetic susceptibility and the clustering in \cref{fig:hf} follow slices of the loss maps at $0.5\,\h{ani}$, $\h{ani}$ and $2\,\h{ani}$. At $0.5\,\h{ani}$ two effects are apparent, the locking up of the system due to interactions at low frequencies and the dispersion of the in-phase response at resonance.
The non-interacting solution is also included for comparison. Its response is flatter.
At lower frequencies and strong fields the clustering is suppressed by the mechanical relaxation of the particle. Stronger fields can easily break the chains apart, smaller amplitudes can not break the chains until the frequency reaches the resonance of the magnetic moment.

The losses of the interacting coupled \llg model peak at \SI{1.5}{\giga\hertz} and \SI{4.5}{\giga\hertz} (\cref{fig:psp_ratio}), where the in-phase response in \cref{fig:hf}(a) changes sign and has its minimum, while the \egg naturally does not show any high frequency resonance.
At strong fields, the chains of \egg particles also partly fall apart, but only below the intrawell relaxation at about \SI{300}{\mega\hertz}.

DDI stiffens the system, effectively freezing the MNPs in place. Near the single-particle resonance, however, precession fragments the network of the coupled \llg particles at $0.5\,\h{ani}$, at $\lambda = 4$ as well as at $\lambda = 6$, while the clusters of \egg particles stay intact (\cref{fig:hf}(b,c)).

Diffusion in these systems is limited because of the small simulation box with periodic boundaries. We can see in \cref{fig:dyn_susc_comp} that for small interaction parameters like $\lambda = 1$ the particles relax individually via Brownian relaxation, which dominates the dynamic susceptibility but the system slows down the more particles agglomerate.
Given that the system at $\lambda = 6$ typically percolates, these results have to be viewed under the consideration that the applied field changes the system. However, even for a percolated system the clusters fragment under resonance.

The driven runs were repeated at $\lambda = 6$ and $H_0 = 0.5\,\h{ani}$ with $N = 1000$ particles, eight times the number of particles in the previous driven runs, at the same volume fraction. Similar to the simulations with $N = 125$ particles, the initial particle network spans the periodic simulation box in all three directions and holds more than \SI{96}{\percent} of the particles.
The driving field dissolves the network at \SI{1.5}{\giga\hertz} within the first \SI{2}{\micro\second}. The loss per cycle increases again with fragmentation to a plateau that agrees with the results for 125 particles within \SI{1}{\percent}.
At \SI{4.5}{\giga\hertz} the network stays largely intact for both sizes, and the losses again agree within \SI{1}{\percent}.
The fragmentation and the plateau in the losses are therefore not an effect of the small box, even though the initial structure percolates for both sizes.

\section{Conclusion}\label{sec:conclusion}
To account for the effects of temperature, interactions and magnetic resonance in magnetic fluids, we implemented magnetization dynamics via the stochastic Landau--Lifshitz--Gilbert equation and coupled it to the mechanical rotation in the molecular dynamics framework \espresso to create a versatile tool.

In zero field the simulations resolve Brownian and \neel relaxation together with magnetic resonance, visible as two peaks in the dynamic susceptibility five orders of magnitude apart for non-interacting particles.
Agglomeration widens the gap between the resonance and the relaxation times, and superparamagnetic particles still agglomerate, as the dipole-dipole interactions slow down their \neel relaxation. However, weak interactions can lead to the opposite effect and speed up the \neel relaxation slightly.

Under a driving field, a chain network introduces a second magnetic resonance at about three times the frequency of the single-particle resonance. Close to the chain resonance, the energy losses of interacting particles exceed those of non-interacting particles, while below the resonance the network freezes the moments and suppresses the losses. Near the single-particle resonance the precession of the moment fragments the network.

We compared the coupled \llg model to the \egg, which omits the high-frequency terms, and showed that accounting for the magnetic resonance is important in understanding how interacting particles respond and dissipate under a fast driving field above the megahertz range.

One limitation of this study is that for the largest interaction parameter in this work, $\lambda = 6$, the system typically percolates through the periodic simulation box, increasing the stability of the chain network across the boundaries. However, the clusters at drive frequencies close to the single-particle resonance still fall apart, and a system with eight times more particles at the same volume fraction gives the same fragmentation and the same energy losses within \SI{1}{\percent}.
Hydrodynamic interactions are not part of this study as they would require a different setup. The particles are uniaxial and kept monodisperse for simplicity.
Another limitation of the model is computational time since, at low frequency or high temperature, many more particles and longer simulation times are required for sufficient signal-to-noise ratio.

This simulation model provides a tool to test material parameters and calculate the expected energy losses of interacting magnetic nanoparticles from low frequencies up to the magnetic resonance.

\section*{Acknowledgments}
This research was funded in whole or in part by the Austrian Science Fund (FWF) [10.55776/P33748] and [10.55776/PIN4281825].
A.A.K. acknowledges funding by the FWF [10.55776/PAT4307624].
D.M. acknowledges funding by the FWF [10.55776/J4915].
S.H. acknowledges financial support by the Vienna Doctoral School in Physics (VDSP).
The authors thank the Austrian Scientific Computing (ASC) for providing the necessary computational resources and Pedro A. S\'{a}nchez and David Zehner for the helpful discussions.

\section*{Data Availability Statement}
The simulation code is openly available at Ref.~\cite{helbig_llg_model_2026}. The data shown in the figures are available from the corresponding authors upon reasonable request.

\section*{AI use disclosure}
The authors used Claude Opus 5.5 and Claude Fable 5.1 and 5.2 (Anthropic) to review and correct code and scripts and prepare the manuscript for submission. All AI-assisted code changes were verified with the test cases of the Supplemental Material, and the authors reviewed all output and take full responsibility for the content of this article.

\section*{Author contributions}
The theory, development of the code, and simulations were performed by S.H. The theory behind the dynamic susceptibility fitting was derived by A.A.K. The manuscript was written by S.H. and all authors discussed and contributed to the final manuscript.

\appendix
\setcounter{equation}{0}
\section{}\label{app:appendix}
\subsection{Velocity Verlet}\label{sapp:vv}

\espresso uses by default the velocity Verlet algorithm for integration, a time-reversible, second-order accurate integrator that is symplectic in the absence of friction.

\Cref{alg:vv} includes the addition of the internal magnetization dynamics in steps 3 and 4 of the Velocity Verlet algorithm.

\begin{algorithm}[H]
	\caption[velocity verlet]{Velocity Verlet Algorithm with coupled molecular and magnetization dynamics}\label{alg:vv}
	\begin{algorithmic}[1]
		\Statex \textbf{Input:} $\boldsymbol{x}$, $\boldsymbol{v}$, $\boldsymbol{n}$, $\boldsymbol{\omega}$, $\boldsymbol{m}$, $\boldsymbol{F}$, $\boldsymbol{\Gamma}$, $\bh{dip}$, $\bh{th}$, $\Delta t$
		\Statex \textbf{Output:} $\boldsymbol{x}'$, $\boldsymbol{v}'$, $\boldsymbol{n}'$, $\boldsymbol{\omega}'$, $\boldsymbol{m}'$, $\boldsymbol{F}'$, $\boldsymbol{\Gamma}'$, $\bh{dip}'$, $\bh{th}'$
		
		\State \Comment{Half-step update for velocities $\boldsymbol{v}$,$\boldsymbol{\omega}$}
		\[
		\boldsymbol{v}_\text{+1/2} = \boldsymbol{v} +
		\frac{\boldsymbol{F}}{\mathcal{M}}\frac{\Delta t}{2} , \quad
		\boldsymbol{\omega}_\text{+1/2} = \boldsymbol{\omega} + \boldsymbol{I}^{-1} \boldsymbol{\Gamma} \frac{\Delta t}{2}
		\]
		
		\State \Comment{Update position $\boldsymbol{x}$ and easy axis orientation $\boldsymbol{n}$}
		\[
		\boldsymbol{x}' = \boldsymbol{x} + \boldsymbol{v}_\text{+1/2} \Delta t, \quad
		\boldsymbol{n}' = \boldsymbol{R} \left( \boldsymbol{\omega}_\text{+1/2} \Delta t , \boldsymbol{n} \right)
		\]
		\Statex \Comment{Mid-step easy axis}
		\[
		\boldsymbol{n}_\text{+1/2} = \boldsymbol{R} \left( \boldsymbol{\omega}_\text{+1/2} \frac{\Delta t}{2} , \boldsymbol{n} \right)
		\]
		
		\State \Comment{Effective field of the Heun stages}
		\[
		\bh{Barnett}(\boldsymbol{m}, \boldsymbol{\omega}_\text{+1/2}) = - \alpha \frac{\boldsymbol{m} \times \boldsymbol{\omega}_\text{+1/2}}{\gamma \myu}
		\]
		\[
		\begin{aligned}
			\boldsymbol{H}(\boldsymbol{m}) = {} & \bh{zee}\left(t + \frac{\Delta t}{2}\right) + \bh{ani}(\boldsymbol{n}_\text{+1/2}, \boldsymbol{m}) \\
			& + \bh{Barnett}(\boldsymbol{m}, \boldsymbol{\omega}_\text{+1/2}) + \bh{dip}(t) + \bh{th}(t)
		\end{aligned}
		\]
		\Statex \Comment{Update the orientation of magnetization $\boldsymbol{m}$ using Heun ($\boldsymbol{m}'$ normalized)}
		\[
		\boldsymbol{\omega}_{m}(\boldsymbol{m}; \boldsymbol{H}) = \frac{\myu\gamma}{1 + \alpha^2} \left(\boldsymbol{H} + \alpha \left(\boldsymbol{m} \times \boldsymbol{H}\right)\right)
		\]
		\[
		\boldsymbol{\omega}_{m,1} = \boldsymbol{\omega}_{m}(\boldsymbol{m}; \boldsymbol{H}(\boldsymbol{m})) , \quad
		\boldsymbol{m}_{\text{pred}} = \boldsymbol{R} \left( \boldsymbol{\omega}_{m,1} \Delta t , \boldsymbol{m} \right)
		\]
		\[
		\boldsymbol{\omega}_{m, 2} = \boldsymbol{\omega}_{m}(\boldsymbol{m}_{\text{pred}}; \boldsymbol{H}(\boldsymbol{m}_{\text{pred}}))
		\]
		\[
		\boldsymbol{m}' = \boldsymbol{R} \left( (\boldsymbol{\omega}_{m,1} + \boldsymbol{\omega}_{m, 2})\frac{\Delta t}{2} , \boldsymbol{m} \right)
		\]
		
		\State \Comment{Compute the interaction and thermal fields, then forces $\boldsymbol{F}$ and torques $\boldsymbol{\Gamma}$ (including the Einstein--de Haas torque) from the new state}
		\[
		\bh{dip}' = \bh{dip}(\boldsymbol{x}', \boldsymbol{m}'), \quad
		\bh{th}' \ \text{newly drawn}
		\]
		\[
		\boldsymbol{F}' = \boldsymbol{F}(\boldsymbol{x}', \boldsymbol{v}_\text{+1/2}, \boldsymbol{m}'),
		\]
		\[
		\boldsymbol{\Gamma}' = \boldsymbol{\Gamma}\left(\boldsymbol{x}', \boldsymbol{n}', \boldsymbol{m}', \boldsymbol{\omega}_\text{+1/2}; \bh{zee}' + \bh{dip}'\right)
		+ \frac{\ms\vm}{\gamma} \, \frac{\boldsymbol{m}' - \boldsymbol{m}}{\Delta t}
		\]
		
		\State \Comment{Update velocities $\boldsymbol{v}$,$\boldsymbol{\omega}$}
		\[
		\boldsymbol{v}' = \boldsymbol{v}_\text{+1/2} +
		\frac{\boldsymbol{F}'}{\mathcal{M}}\frac{\Delta t}{2} , \quad
		\boldsymbol{\omega}' = \boldsymbol{\omega}_\text{+1/2} + \boldsymbol{I}^{-1} \boldsymbol{\Gamma}' \frac{\Delta t}{2},
		\]
		
	\end{algorithmic}
\end{algorithm}

The prime symbol $'$ denotes the variables at the time step $t + \Delta t$.
In order to get the most accurate results for the energy calculations, we used the same shared time step for the magnetic and mechanical integration $\Delta t \approx \SI{2}{\pico\second}$ for most simulations, down to $\SI{0.5}{\pico\second}$ for high frequency AC fields.
An implicit, unconditionally stable coupling would permit larger steps in principle, but smear out the precessional dynamics we explicitly resolve here and would require costly nonlinear solves for interacting particles.
We therefore use a staggered scheme, which can be further accelerated by magnetic sub-stepping within each mechanical time step.

For rotation, we use Rodrigues' rotation formula \cite{cheng_historical_1989}
\begin{equation}
    \boldsymbol{R}(\boldsymbol{\varphi}, \boldsymbol{\nu}) = \boldsymbol{\nu}
    + \frac{\sin(\varphi)}{\varphi}\,\boldsymbol{\varphi} \times \boldsymbol{\nu}
    + \frac{1 - \cos(\varphi)}{\varphi^2}\,\boldsymbol{\varphi} \times (\boldsymbol{\varphi} \times \boldsymbol{\nu})\;,
\end{equation}
where $\varphi = \lVert\boldsymbol{\varphi}\rVert$ and $\boldsymbol{\varphi}$ is the rotation vector of the step in question.
The particle orientation is stored as a unit quaternion and advanced by the second-order scheme of Omelyan~\cite{omelyan_numerical_1998}. The rotation this update induces on the body frame in step~2 is denoted by $\boldsymbol{R}$. The mid-step orientation is reconstructed on the quaternion from $\bv{n}'$, since the orientation is advanced in place and $\bv{n}$ is no longer available at that point.

Because the magnetization evolves on the fast precessional time scale, far below the translational and rotational one, step~3 may also be sub-cycled. The Heun update (predictor, corrector, normalization) is then repeated with a magnetic time step $\Delta t_\text{mag} < \Delta t$ until the full interval $\Delta t$ is covered, which keeps the fast precession resolved without paying for the force evaluation at every magnetic step. However, sub-cycling is not used for the results reported here.

In either case the external, dipolar and thermal contributions to $\boldsymbol{H}$ are held fixed across the magnetic step, and only the $\boldsymbol{m}$-dependent per-particle contributions, anisotropy and Barnett, are re-evaluated. The thermal field is drawn once per mechanical step, so the predictor and the corrector of each Heun step share one sample as the Stratonovich interpretation requires, and the stochastic rotation accumulated over $\Delta t$ carries the variance required by the fluctuation--dissipation relation.

The price is that the coupled algorithm is a split scheme, and the update of the dipole orientation and of the field components is therefore not fully synchronous with the velocity Verlet sequence. The magnetic map is applied once over the full mechanical step, after the positions and orientations have been updated and before the forces are recomputed. The composition is sequential rather than symmetric, so the coupled method is of first order in the shared time step, while the magnetic update on its own is of second order. A zero-temperature convergence test with the mechanical degrees of freedom active gives a convergence order of 2.0 in $\Delta t_\text{mag}$ at fixed $\Delta t$.
Between \SI{2}{\pico\second} and \SI{0.5}{\pico\second} reducing the time step changes the seed-averaged loss per cycle by less than \SI{1}{\percent} for both the coupled \llg model and the \egg, within the seed-to-seed scatter.

\subsection{The \egg}\label{sapp:egg}
Ref. \cite{shliomis_theory_1994} developed a model to study the \neel and Brownian relaxation.
In this model the magnetic moment (egg yolk) and the particle's lattice (egg shell) are coupled via the anisotropy energy (egg white), giving it the name \egg.
The field in the \egg is the same used for the \llg but without the Barnett field $\h{Barnett}$
\begin{equation}\label{eq:egg}
    \bdv{m} = \bv{\omega} \times \bv{m} - \frac{\myu \gamma \alpha}{1 + \alpha^2} \bv{m} \times \bigl[ \bv{m} \times \bh{eff}\bigr]\;,
\end{equation}
where the first term on the RHS ensures that the magnetic moment rotates with the particle and only the damping term of the \llg is kept for the magnetization dynamics.

The rotation of the particles is guided by the simplified equation of motion
\begin{equation}\label{eq:eggrot}
    \zeta_\text{r} \, \bv{\omega} = 2\ku\vm \, (\bv{m} \cdot \bv{n}) \, \bv{n} \times \bv{m} + \bv{\Gamma}_\text{th} \; , \qquad \bdv{n}=\bv{\omega} \times \bv{n} \; ,
\end{equation}
where the first term on the RHS is the anisotropy torque.
The \egg is an overdamped system that does not contain any inertia and thus can be simulated with the Brownian dynamics integrator.

\bibliography{references.bib}
\end{document}

\title{Supplemental Material for ``Resonance, losses, and fragmentation of dipolar chain networks in magnetic fluids''}

\begin{abstract}
    This supplemental material for the main text contains sections about model verification and energy losses. The first section deals with the verification tests for the implementation of magnetization dynamics with the Landau--Lifshitz--Gilbert equation in \espresso.
    The second section is about the derivation of the energy losses and the critical frequency for field-induced magnetization reversal. Lastly, a short description for the attached videos is given.
\end{abstract}
\maketitle

\section{Verification test cases}\label{ssup:res_verify}
In order to verify our simulation model with the implementation of the Landau--Lifshitz--Gilbert equation (\llg), we collected various analytic solutions and test cases from previous works to compare and also added a new test for the magnetomechanical coupling. The first test examples in \cref{ssup:sw,ssup:prec} verify the implementation of magnetization dynamics in \espresso in the limiting case of a mechanically fixed particle, then follow the verification of the implementation of the stochastic \llg in \cref{ssup:spectra,ssup:eq_mag,ssup:switching_rate}, and then, in \cref{ssup:mag_mech}, we verify the coupling of internal magnetization dynamics to mechanical rotation.
The dynamic susceptibility in the main text (see \cref{M-ssec:res_susc}) is tested against Ref. \cite{raikher_effective-field_2007} and shows the presence of both relaxation and precession-damping processes in the system.

The verification tests are based around a similar set of parameters and will state where they differ from this base set, that is based on the main text. The particles are all identical and non-interacting with a Gilbert damping $\alpha = 0.08$, the anisotropy constant $\ku = \SI{10}{\kilo\joule\per\cubic\meter}$, the saturation magnetization $\ms = \SI{400}{\kilo\ampere\per\meter}$, and a radius $a_\text{m} = \SI{9}{\nano\meter}$ with no shell and a density of $\rho = \SI{5170}{\kilo\gram\per\cubic\meter}$. Thermal simulations were run at $T = \SI{310}{\kelvin}$, and rotating particles were suspended in a fluid with dynamic viscosity $\eta = \SI{0.695}{\milli\pascal\second}$.

\subsection{Stoner--Wohlfarth model}\label{ssup:sw}
A standard way to test the implementation of the \llg is to compare the low frequency hysteresis with the athermal equilibrium state of a mechanically fixed particle. For only anisotropy and Zeeman fields, this equilibrium is given by the Stoner--Wohlfarth model \cite{stoner_mechanism_1948}.
The energy is the sum of the anisotropy and Zeeman terms
\begin{align}\label{eq:sw}
	E &= E_{\text{ani}} & + & E_{\text{zee}} & \\
	&= \ku \vm \sin^2(\phi - \theta) & - & \myu \ms \vm \h{zee} \cos(\theta)\;, &
\end{align}
where $\phi$ is the angle between the applied field and the easy axis, and $\theta$ is the angle between the applied field and the magnetic moment.
The equilibrium orientation follows from the stationary condition $\pdv{E}{\theta} = 0$ selecting the stable minima. As the field is swept, the moment stays in a local minimum until it becomes unstable and switches, which results in hysteresis.

\begin{figure}[htbp]
	\centering
	\includegraphics[width=1\linewidth]{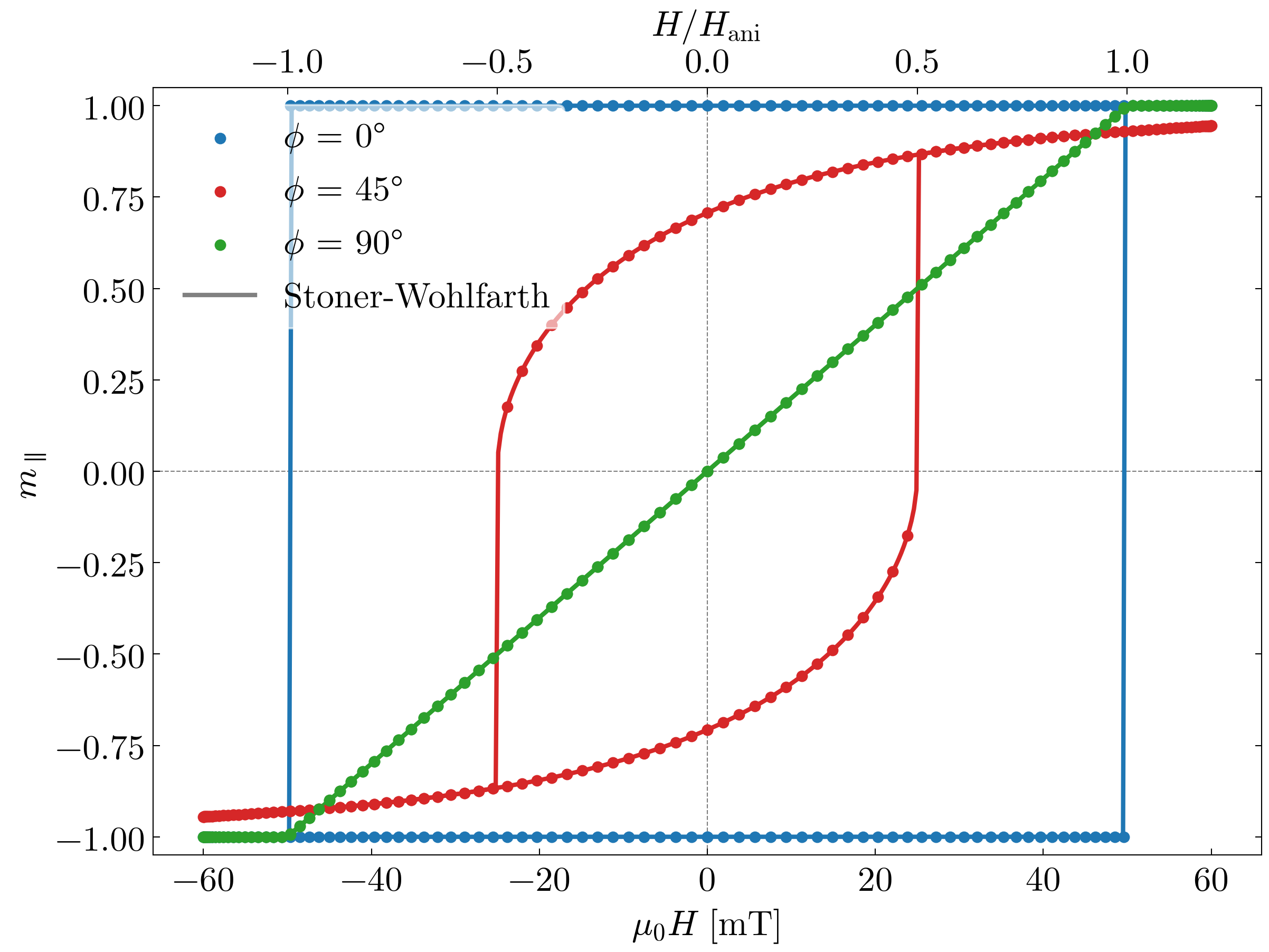}
	\caption[Stoner--Wohlfarth model]{The Stoner--Wohlfarth model compared to the simulations for the mechanically fixed easy axis tilted at $\phi = \ang{0}$, \ang{45} and \ang{90} relative to the applied field. The markers represent the results of the simulations and the lines the analytical solution with the Stoner--Wohlfarth model. $m_\parallel$ is the component of $\bom = \boldsymbol{M}/\ms$ along the applied field.
	}
	\label{fig:stonerwohlfarth}
\end{figure}
\Cref{fig:stonerwohlfarth} compares the analytical results from \cref{eq:sw} with the numerical simulations, which agree well in the quasi-static limit ($H_0 = 1.2 \h{ani}$, $f = \SI{1}{\kilo\hertz}$). Shown are the easy-axis loop ($\phi = \ang{0}$), the minimum-coercivity loop ($\phi = \ang{45}$), and the hard-axis loop ($\phi = \ang{90}$). At \ang{0} a small perturbation was applied to break the unstable symmetry and allow switching.

\subsection{Magnetic precession}\label{ssup:prec}
While the Stoner--Wohlfarth model only predicts the equilibrium state, our implementation additionally captures the continuous dynamics of the magnetization leading up to it. A simple way to confirm the precession of the magnetization as described by the \llg in \cref{M-eq:rllg} is to compare the simulated precession frequency with the analytic one. We compare with \cite{wolfschwenger_molecular_2024} and the analytical solution again for a mechanically fixed particle at zero temperature with zero anisotropy, an external field of $\myu H_0 = \SI{20}{\milli\tesla}$ and a Gilbert damping constant $\alpha = 0.01$.
\begin{figure}[H]
	\centering
	\includegraphics[width=\linewidth]{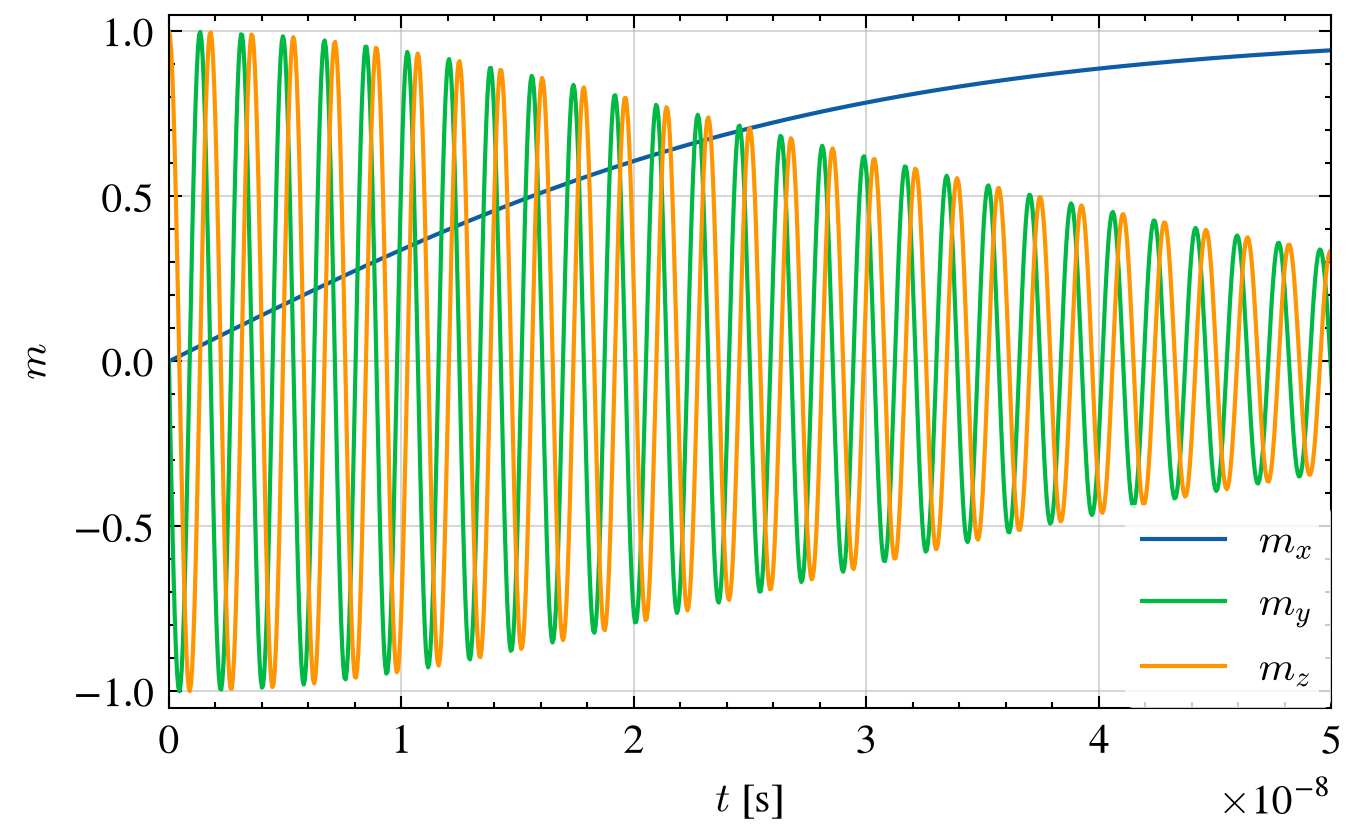}
	\caption[precession of the magnetic moment]{The precession of the magnetic moment around an applied field along the $x$ axis.}
	\label{fig:timeevo}
\end{figure}
Our simulations show the precession of the dipole (see \cref{fig:timeevo}), and its fast Fourier transform gives the precession frequency $f \approx \SI{0.5604}{\giga\hertz}$, which agrees with the Gilbert-normalized Larmor frequency
\begin{equation}
	f_\text{L} = \frac{\gamma}{2 \pi (1 + \alpha^2)} \myu H_0\;
\end{equation}
for $\frac{\gamma}{2 \pi} \approx \SI{28}{\giga\hertz\per\tesla}$.

\subsection{Spectra of the thermal field and single spin} \label{ssup:spectra}
The implementation of magnetization dynamics with thermal fluctuations in the existing molecular dynamics framework \espresso for this section and the following \cref{ssup:eq_mag,ssup:switching_rate} was adapted from Leliaert \textit{et al.} \cite{leliaert_adaptively_2017}.

\begin{figure}[htbp]
	\centering
	\includegraphics[width=1\linewidth]{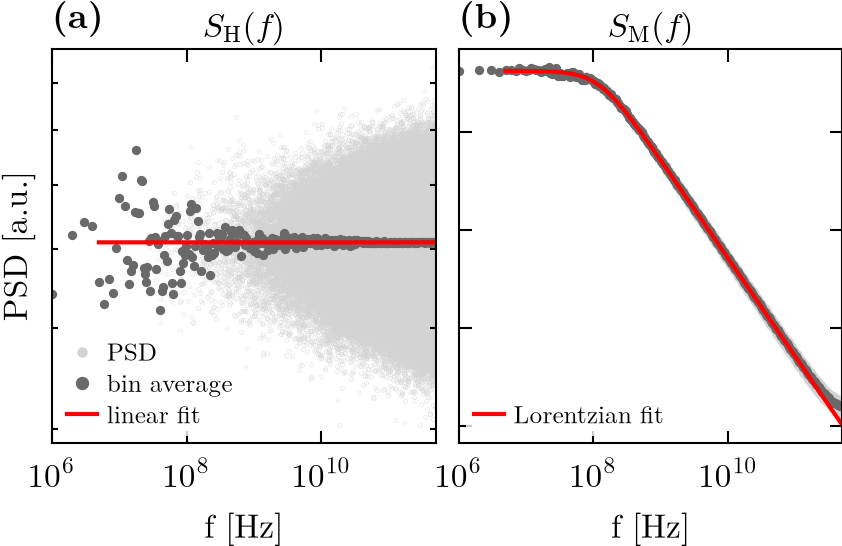}
	\caption[Thermal spectra]{(a) Power spectral density $S_\text{H}$ of the thermal field. (b) Power spectral density $S_\text{M}$ of a single spin. The light gray points are the spectra estimated with Welch's method \cite{welch_use_1967} with segments of \SI{1}{\micro\second}, and the dark gray points their averages over 300 logarithmically spaced frequency bins. The red lines are fits to the full spectra, a linear fit for the white-noise level in (a) and \cref{eq:s_m} in (b).
    }
	\label{fig:single_spin}
\end{figure}

The thermal field is drawn independently at each time step from a Gaussian distribution of \cref{M-eq:gauss}, and is therefore $\delta$-correlated in time as in \cref{M-eq:htherm}, and by the Wiener--Khinchin theorem \cite{khintchine_korrelationstheorie_1934} its power spectral density is frequency independent
up to the Nyquist frequency $1/(2\Delta t)$, see \cref{fig:single_spin}(a).

Without deterministic contributions to the effective field, the orientation of the dipole moment performs a random walk on the unit sphere, driven only by thermal fluctuations \cite{coffey_thermal_2012}. The resulting orientational autocorrelation decays exponentially, so its power spectrum is a Lorentzian
\begin{equation}\label{eq:s_m}
	S_\text{M}(f) \propto \frac{1}{1 + (f/f_\text{c})^2}\;.
\end{equation}
The cut-off frequency is given by
\begin{equation}
    f_\text{c} = \frac{1}{2\pi\tau_\text{D}} = \frac{\alpha}{1+\alpha^2}\frac{\gamma \kb T}{\pi \ms \vm}\;.
\end{equation}

Since the vertical scale is arbitrary, the meaningful comparison is the shape along with the position of the corner. The simulated data reproduce the plateau, the $f^{-2}$ tail, and the corner, fitted at \SI{124.3}{\mega\hertz} against the predicted \SI{124.9}{\mega\hertz}, see \cref{fig:single_spin}(b).
The spectral simulations were performed for one particle with a radius $a_\text{m} = \SI{4.5}{\nano\meter}$, without crystalline anisotropy and a time step of \SI{1}{\pico\second}.

\subsection{Equilibrium magnetization}\label{ssup:eq_mag}
A general test of the magnetization in thermal equilibrium can be achieved by comparing the numerical simulations with the analytic Langevin solution
\begin{equation}\label{eq:lang}
	\mathcal{L} (\xi) = \frac{1}{\tanh{\xi}} - \frac{1}{\xi}\;,
\end{equation}
where $\xi$ is the Langevin parameter introduced in \cref{eq:xi}.

For an ensemble of non-interacting particles with randomly oriented but immobilized easy axes, the equilibrium magnetization can be calculated from a partition function $Z$ according to \cite{kuznetsov_equilibrium_2018, mostarac_thermal_2025}
\begin{equation}\label{eq:lang_rand}
	\langle m \rangle = \int_{0}^{\pi/2} \frac{\partial_\xi Z (\xi,\sigma,\phi)}{Z(\xi,\sigma,\phi)} \sin(\phi) \text{d} \phi\;,
\end{equation}
where $\langle m \rangle$ is the average magnetization component of a particle system parallel to the field, and $Z$ is the partition function of the magnetic moment for a fixed easy-axis orientation $\phi$ and energy barrier $\sigma$ of \cref{M-eq:sigma}.
For an in-depth derivation of the partition function and of \cref{eq:lang_rand}, we refer the reader to the aforementioned paper \cite{mostarac_thermal_2025}.

\begin{figure}[H]
	\centering
	\includegraphics[width=1\linewidth]{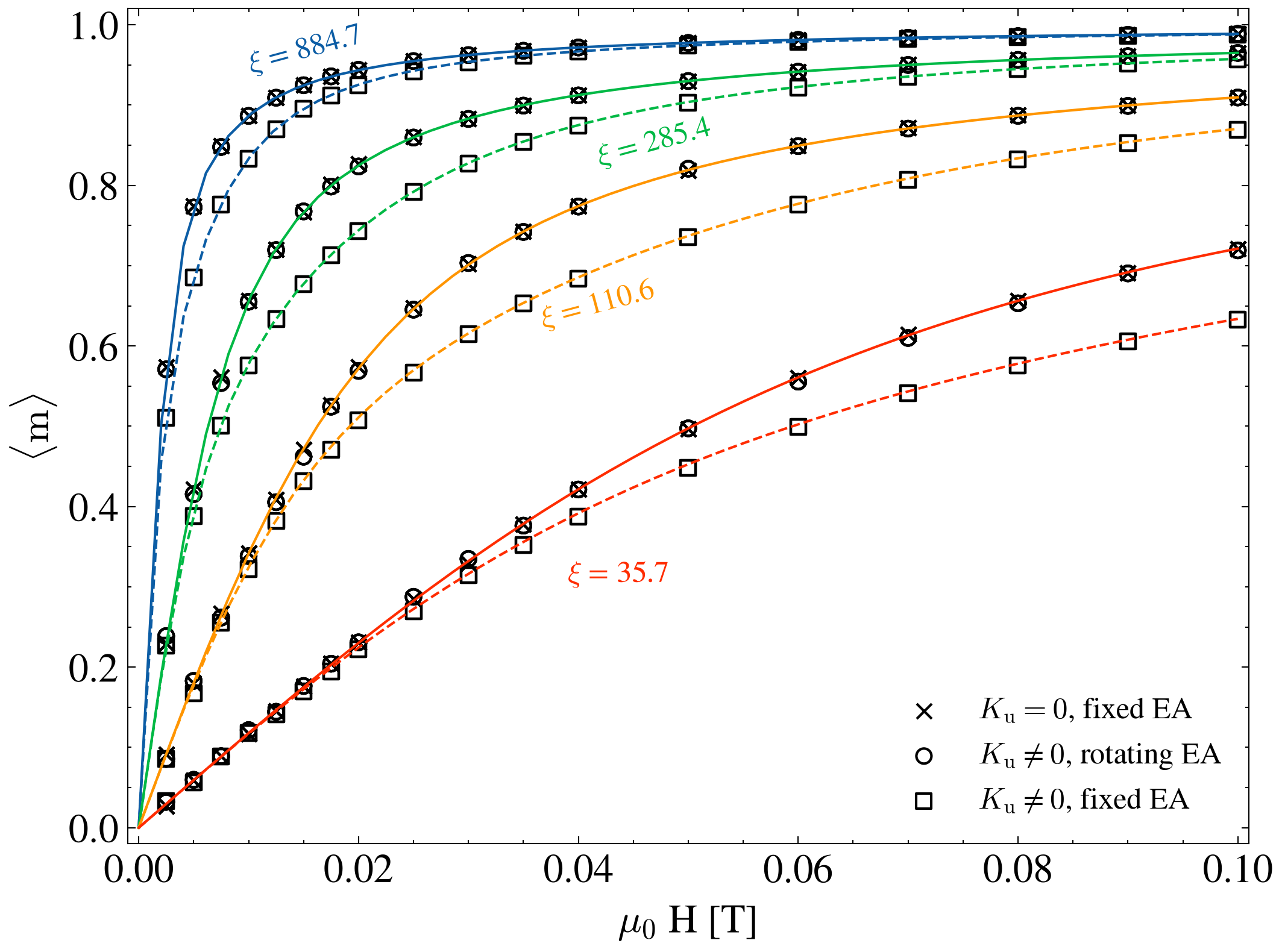}
	\caption[Equilibrium curves]{The equilibrium curves for (a) fixed particles with zero anisotropy, (b) for fixed particles with non-zero anisotropy and (c) freely rotating particles with non-zero anisotropy. The $\xi$ values correspond to the field value $\myu H = \SI{1}{\tesla}$. Each data point corresponds to a simulation result and the lines to the analytical solution.}
	\label{fig:lang}
\end{figure}

We present three different test cases here (see \cref{fig:lang}): (a) The free dipole moment without anisotropy, (b) for randomly oriented but mechanically fixed particles with finite anisotropy energy and (c) with finite anisotropy and the particles being able to rotate freely.

The first and last cases lead to the same equilibrium as predicted by the Langevin equation but on a different time scale. (a) relaxes predominantly with the Debye time $\tau_\text{D}$, while (c) relaxes with an effective relaxation time calculated from the Brownian and \neel relaxation time, see \cref{M-eq:rel_time}. In both cases the Langevin magnetization proves to be the correct theoretical model for non-interacting particles. Re-scaled to the same $\xi$ value the curves would look identical. In contrast the results for the fixed particles with finite anisotropy (b) depend on size and temperature.

The equilibrium curves in \cref{fig:lang} are calculated for combinations of different radii of \SI{4.5}{\nano\meter} and \SI{9}{\nano\meter} and temperatures \SI{100}{\kelvin} and \SI{310}{\kelvin}. Each data point in the figure represents a simulation result.
The number of particles $N = 512$ and total simulated time $t_\text{sim} = \SI{10}{\micro\second}$ are kept constant throughout these simulations. We also keep the energy barrier for the non-zero $\sigma$ simulations constant at $\sigma = 5$ by varying the anisotropy constant to compensate for the change in volume.

\subsection{Thermal switching rate}	\label{ssup:switching_rate}
\begin{figure}[H]
	\centering
	\includegraphics[width=1\linewidth]{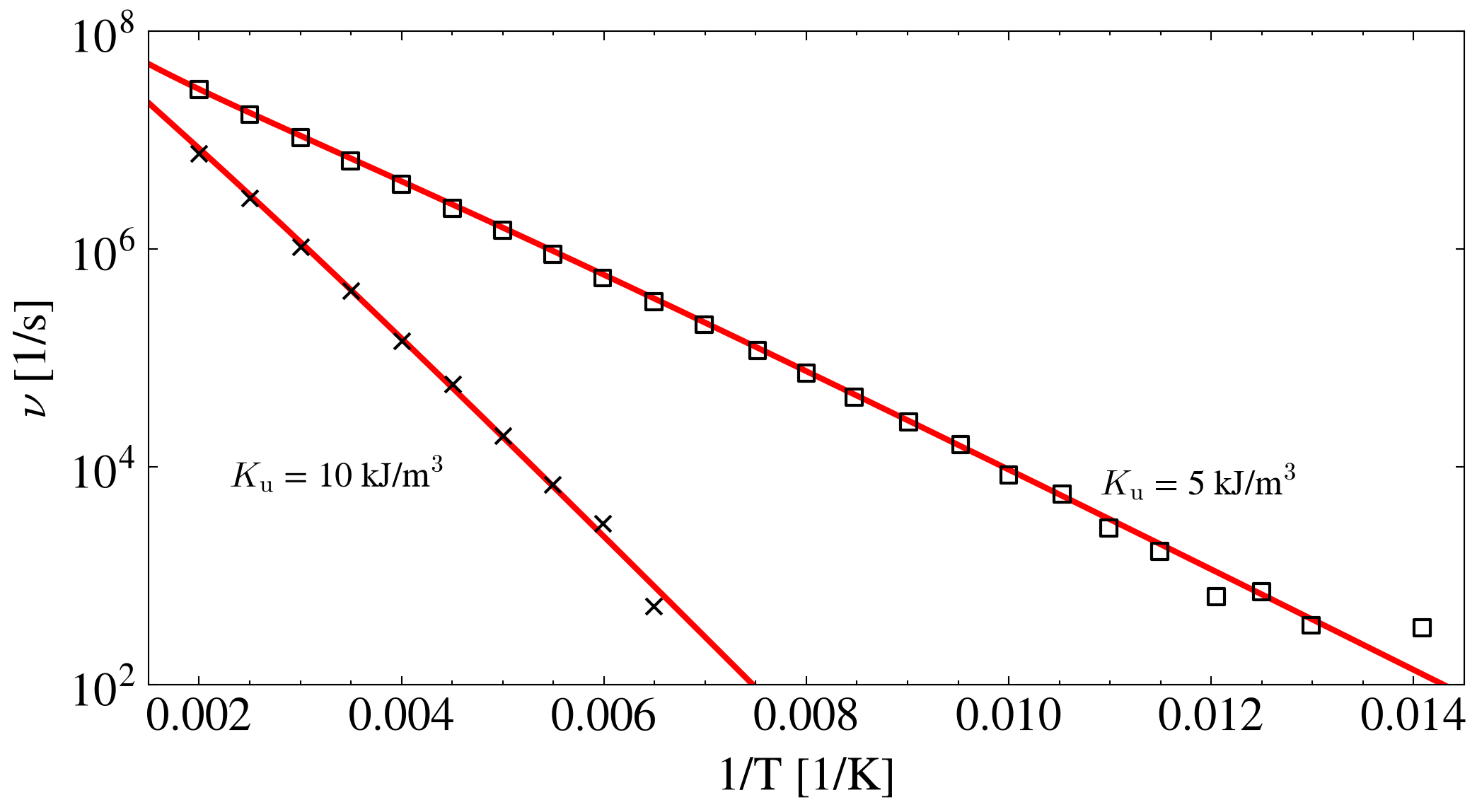}
	\caption[switching rate]{The switching rate depicted in an Arrhenius plot for anisotropy values of \SI{5}{\kilo\joule\per\cubic\meter} and \SI{10}{\kilo\joule\per\cubic\meter}. The data points correspond to individual simulations and the red lines to $\nu = 1/(2\tau_\text{N})$ with \cref{M-eq:neel}. Rates below \SI{300}{\per\second} cannot be resolved within \SI{1}{\micro\second} and are not shown.}
	\label{fig:switching_rate}
\end{figure}

The thermal switching rate is used to verify the switching behavior of a single magnetic moment in the absence of an external field. From a perfect alignment along the easy axis, $\langle m \rangle$ of mechanically fixed particles decays as $\text{e}^{-t/\tau_\text{N}}$ with the \neel relaxation time $\tau_\text{N}$ of \cref{M-eq:neel} \cite{cregg_approximate_1994}. Since the zero-field potential is symmetric, the escape rate out of one well is $\nu = 1/(2\tau_\text{N})$, so we halve the fitted decay rate to obtain $\nu$. For $\sigma \gg 1$ this reduces to Brown's rate $\nu = \tau_0^{-1}\sqrt{\sigma/\pi}\,\text{e}^{-\sigma}$, with $\sigma$ of \cref{M-eq:sigma} and $\tau_0$ of \cref{M-eq:t0} \cite{william_fuller_brown_thermal_1963,coffey_thermal_2012}, which is up to \SI{20}{\percent} too high at the barriers $\sigma \approx 2$ to 14 of \cref{fig:switching_rate}.

Each data point in \cref{fig:switching_rate} was simulated with \num{10000} mechanically fixed particles over \SI{1}{\micro\second}. Below about \SI{90}{\kelvin} for $\ku = \SI{5}{\kilo\joule\per\cubic\meter}$ and \SI{170}{\kelvin} for \SI{10}{\kilo\joule\per\cubic\meter}, there are too few switching events in this window to resolve the rate. For rates above \SI{2e4}{\per\second} the simulated values lie within \SI{10}{\percent} of $1/(2\tau_\text{N})$ with \cref{M-eq:neel}.

\subsection{Magnetomechanical coupling}\label{ssup:mag_mech}
The coupling between the magnetic dipole and the particle's crystal lattice is guided by three effects. The most dominant is the uniaxial anisotropy energy, which manifests itself as a torque for the lattice and as a field for the dipole.
Two more effects ensure the correct transfer of angular momentum between lattice and dipole,
the Barnett field \cite{barnett_magnetization_1915} and the Einstein--de Haas (EdH) torque \cite{einstein_experimental_1915}.

\begin{figure}
    \centering
    \includegraphics[width=1\linewidth]{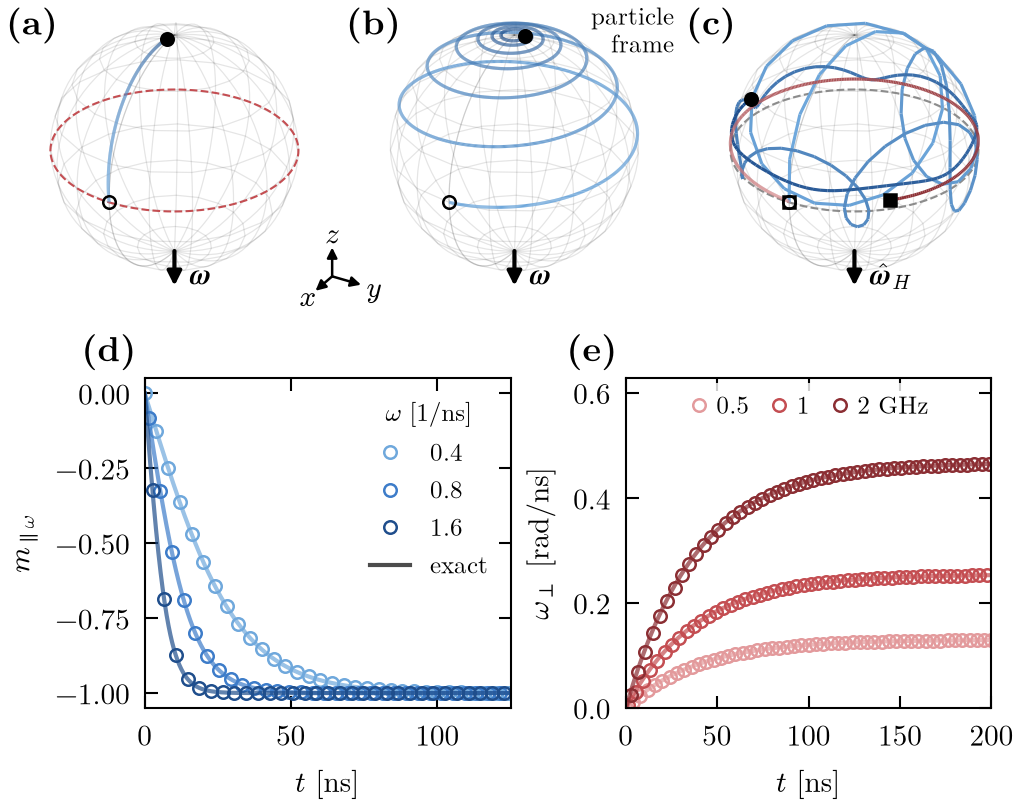}
    \caption{Magnetomechanical coupling of a single particle with the coupled \llg model at zero temperature and zero anisotropy. (a), (b) and (d) test the Barnett effect with a particle under constant rotation, (c) and (e) test the EdH torque with a rotating field. The circles in (d) and (e) indicate the simulation results, while the lines trace the analytic solution. (a) the trajectory of the dipole moment at $\omega = \SI{0.8}{\per\nano\second}$ in the laboratory frame of reference and (b) in the particle frame of reference. (c) Rotating field at \SI{1}{\giga\hertz}, with the plane of the field dashed. (d) Relaxation of the moment along the rotation axis for the run in (a) and two more rotation rates. (e) Component of the particle's angular velocity perpendicular to the plane of the field for different field frequencies.}
    \label{fig:bar_edh}
\end{figure}

The Barnett field enters as the Gilbert damping taken relative to the rotating particle, as in \cref{M-eq:hbarnett}, and the EdH torque derives from the change of spin angular momentum $-S\bom$, with $S=\ms\vm/\gamma$, as in \cref{M-eq:edh}.
To test these effects, a single particle is simulated at zero temperature without magnetic anisotropy and with viscosity $\eta=\SI{0.695}{\milli\pascal\second}$, lowered to $\eta=\SI{0.695}{\micro\pascal\second}$ for the EdH test in \cref{fig:bar_edh}(c) and (e) to better showcase this weak effect.
Although the particle is simulated without magnetic anisotropy, the simulation keeps track of the orientation to observe a change in rotation and study the effects.

The Barnett field is tested by applying a constant rotation via external torque, which induces the field $-\bv{\omega}/\gamma$ in the particle frame and tilts the magnetization onto the rotation axis, antiparallel to $\bv{\omega}$ \cite{kikuchi_minimum_1956} as
\begin{equation}
    m_{\parallel\omega} (t) = -\tanh \left( \frac{\alpha\; \omega\; t}{1 + \alpha^2} \right )\;.
\end{equation}
The trajectories of the dipole in \cref{fig:bar_edh}(a), (b) and (d) match the analytic solution, with a relaxation rate matched to \SI{0.02}{\percent} for all three angular velocities, once the spin-up of the imposed rotation within $I/\zeta_\text{r} \approx \SI{40}{\pico\second}$ is accounted for.

On the other hand, the EdH torque is tested with a field rotating with an angular frequency $\frac{\omega_H}{2 \pi} = 0.5$, $1$ and $\SI{2}{\giga\hertz}$ and a field strength of $\myu H = \SI{0.2}{\tesla}$. The moment is dragged along with the field by the damping torque, which acts back on the lattice.
From the equation of motion in \cref{M-eq:eom}, derived from the balance of angular momentum of spin and particle, the torque of the field cancels against the precession term in $\bdv{S}$ of \cref{M-eq:edh} and leaves
\begin{equation}\label{eq:lattice}
    I \bdv{\omega} = \alpha S\;\bv{m} \times \bigl( \bdv{m} -\bv{\omega} \times \bv{m} \bigr) - \zeta_\text{r} \bv{\omega}.
\end{equation}
Here $I$ is the moment of inertia and $\zeta_\text{r}$ the rotational friction coefficient of the particle.
The moment rotates with the field and then the particle spins up from $\bv{\omega}(0)=\bv{0}$ as
\begin{equation}\label{eq:edh_rot}
    \omega_\perp(t) = \frac{\kappa \omega_H}{\kappa + \zeta_\text{r}} \bigl(1 - e^{-t/\tau_I} \bigr)\;,
\end{equation}
with $\omega_\perp$ the component of $\bv{\omega}$ normal to the plane of rotation, $\kappa = \alpha S(1 - m_\perp^2)$ the damping coefficient of the moment against the lattice and the EdH spin-up time $\tau_I = I/(\kappa + \zeta_\text{r})$.
The magnetic moment rotates at a slight tilt out of the field's plane $m_\perp$.
With $\kappa$ at the steady $m_\perp$, the simulated $\omega_\perp$ follows \cref{eq:edh_rot} to \num{5e-5} of the steady rate after a short delay in which the moment settles (see \cref{fig:bar_edh}(c) and (e)), with the steady rate $\kappa \omega_H / (\kappa + \zeta_\text{r})$~\cite{lyutyy_dissipation-induced_2019}.
Meanwhile, the steady $m_\perp$ grows with $\omega_H$ as
\begin{equation}
    m_\perp = -\frac{\omega_H/\gamma}{\sqrt{(\myu H)^2+(\omega_H/\gamma)^2}}\;,
\end{equation}
which the simulations match to \num{4e-4} at all three frequencies.
The EdH torque is the same coupling as the Barnett field but seen from the particle's lattice.

\section{Energy losses}\label{sup:res_energy}
The energy dissipated per cycle is given by the area of the hysteresis loops
\begin{equation}\label{eq:etot}
	E_\text{tot} = -\myu \vm \oint_c \boldsymbol{M} \; \text{d}\bh{zee} \;,
\end{equation}
where $\boldsymbol{M} = \boldsymbol{m} \ms$.  It is evaluated over a full field cycle $c$ in dynamic equilibrium, i.e., once transients have decayed and the magnetization follows a stable periodic response.
The reported losses in the main text are calculated with this formula.
The losses can also be optionally decomposed into magnetic and friction losses by calculating variations of the hysteresis \cite{helbig_self-consistent_2023}, or instantaneous losses \cite{durhuus_conservation_2024}.

The decomposition is restricted in two ways.
At finite temperature the decomposition $E_\text{tot} = E_\text{mag} + E_\text{rot}$ holds in the cycle and ensemble mean rather than in every single cycle.
When interactions through the dipolar field $\bh{dip}$ are included, the decomposition fails on a per-particle level, but it is still closed over the ensemble.
In the dynamic equilibrium the energy taken from the field over one cycle equals the energy dissipated
\begin{equation}\label{eq:parts}
	-\myu \ms \vm \oint_c \boldsymbol{m} \; \text{d}\bh{eff,0} = \myu \ms \vm \oint_c \bh{eff,0} \; \text{d}\boldsymbol{m} \;.
\end{equation}
At finite temperature, $\bh{eff,0}$ denotes the deterministic field of \cref{M-eq:heff0}, where the stochastic field $\bh{th}$ is excluded.

Both forms are equal because every function of the state returns to its initial value after one field period, which removes the boundary term of the partial integration. Neither integral is zero, since the moment lags behind the field and the trajectory encloses a finite area, which is the hysteresis. Any conservative field contribution, whose work over the cycle vanishes, drops out, so that a net loss remains only from the explicit time dependence of the applied field, by the rotation of the easy axis and the Barnett field.

\subsection{Magnetic loss channel}\label{ssup:e}
The magnetic losses are a result of the relative motion of the magnetic spin to the particle's lattice leading to Gilbert dissipation, while the viscous losses result from relative motion of the particle to the surrounding fluid resulting in surface friction.
In this section we present several ways to calculate the individual loss channels in dynamic equilibrium for non-interacting particles.

One way to calculate the magnetic dissipation losses is from the effective field
\begin{equation}\label{eq:m_loss}
	E_\text{mag} = -\myu \ms \vm \oint_c \boldsymbol{m} \; \text{d}\bh{eff,0}\;.
\end{equation}
For a particle at rest, inserting \cref{M-eq:rllg} into the partially integrated form shows that this is not just a definition but the integrated Gilbert dissipation
\begin{equation}\label{eq:gilbert_id}
	\myu \ms \vm \; \bh{eff,0} \cdot \bdv{m} = \frac{\alpha \ms \vm}{\gamma} \left| \bdv{m} \right|^{2} \geq 0 \;,
\end{equation}
since the precession term does no work and only the damping term survives. If $\bh{th}$ were included, its contribution would be exactly the bath term of \cref{eq:inst_loss}, which cancels the resolution-dependent part of the Gilbert dissipation and leaves the finite net heating.
The heat is carried to the lattice by the rate relative to the particle body, $\bdv{m}' = \bdv{m} - \boldsymbol{\omega} \cross \boldsymbol{m}$.

Another way to calculate the magnetic losses is by calculating the hysteresis in the co-rotating frame of reference. For that reason, we build a basis transformation matrix for each time step to rotate the vectors for the magnetic moment and the external field into the local frame of reference of the particle. $\boldsymbol{n}$ is the unit vector that points in the direction of the easy axis, $\boldsymbol{h}$ is the unit vector that represents the direction of the external field
\begin{equation}
	\mathbf{R}=
	\begin{bmatrix}
		\boldsymbol{n} ,& \frac{\boldsymbol{n} \times \boldsymbol{h}}{\lvert \boldsymbol{n} \times \boldsymbol{h} \rvert } ,& \frac{\boldsymbol{n} \times ( \boldsymbol{n} \times \boldsymbol{h} )}{\lvert \boldsymbol{n} \times ( \boldsymbol{n} \times \boldsymbol{h} ) \rvert }
	\end{bmatrix}\;.
\end{equation}
This matrix corresponds to the transpose of the rotation from laboratory to particle frame.

In the rare case where $\boldsymbol{n} \parallel \boldsymbol{h}$ the matrix becomes singular and poorly defined when close. In the case of perfect alignment, we add a small inclination to the component of the easy axis perpendicular to the field axis $\Delta n_\perp = 10^{-12}$. Thermal fluctuations naturally break this symmetry effect.

Due to the construction of the basis transformation, the anisotropy field stays along the first basis vector and its cyclic work vanishes, and the only component contributing to the co-rotating effective field and net cyclic work is the Zeeman field.
The transformation of field $\bh{zee}' = \mathbf{R}^\top \bh{zee}$ and magnetization $\boldsymbol{M}' = \mathbf{R}^\top \boldsymbol{M}$ allow us to calculate the average magnetic losses in the local frame of reference, denoted by the prime symbol $'$
\begin{equation}\label{eq:emag}
	E_\text{mag} = -\myu \vm \oint_c \boldsymbol{M}' \; \text{d}\bh{zee}'\;.
\end{equation}
This is the method used to calculate the magnetic losses in \cref{fig:PSP}.
The basis transformation removes the rotation of the easy axis and with it the viscous losses, and reduces the problem to a parallel and perpendicular component. The spin of the particle about $\bv{n}$ is not followed by this frame, but no deterministic torque acts about the uniaxial easy axis.
This holds for the integrated losses but not for the integrands, since scalar products are invariant under the rotation while the differentials transform as
\begin{equation}\label{eq:frame_diff}
	\text{d}\boldsymbol{H}' = \mathbf{R}^{\top} \text{d}\boldsymbol{H} + ( \text{d}\mathbf{R}^{\top} ) \boldsymbol{H} \;.
\end{equation}
The frame-rotation term redistributes the contributions between the two channels. Both the cancellation of the anisotropy field and the agreement of the two routes therefore hold per cycle and not at every instant, as $\bh{ani}$ drives $\bdv{m}$.

Durhuus \textit{et al.} \cite{durhuus_conservation_2024} defined the instantaneous power losses from magnetic processes as
\begin{multline}\label{eq:inst_loss}
    P_{\text{mag}} = -\frac{\alpha \ms \vm}{\gamma} ( [ \boldsymbol{\omega}_m - \boldsymbol{\omega} ] \cross \boldsymbol{m} )^2 \\ + \myu \ms \vm ( [ \boldsymbol{\omega}_m - \boldsymbol{\omega} ] \cross \boldsymbol{m} ) \cdot \bh{th}\;.
\end{multline}
Here, $\boldsymbol{\omega}_m$ is the angular velocity of the magnetic moment, $\bdv{m} = \boldsymbol{\omega}_m \cross \boldsymbol{m}$ as in \cref{M-eq:dip_omega}, and $\boldsymbol{\omega}$ is the angular velocity of the particle.
The velocity difference makes it clear that only the relative motion of the dipole to the particle's lattice is relevant for the magnetic losses induced by an applied magnetic field. The bracket is therefore the lattice-relative rate, so the first term is \cref{eq:gilbert_id} evaluated with that rate and the second term is the work of the thermal bath on the moment. Both cancel on average in the absence of a driving field, and under an alternating drive the remaining imbalance is the heating power. In the convention of \cref{eq:m_loss} the dissipated energy is positive, so the losses enter the decomposition as $-P_\text{mag}$.

The instantaneous losses have the advantage of not requiring a complete closed cycle but instead require a lot of additional information of stochastic terms and increased time resolution in order to clean the noisy data in post-processing. On the other hand, the hysteresis variations are easier to compute and do not require additional information, but only work in the dynamic equilibrium and for complete cycles. The magnetic losses reported here are taken from the hysteresis variation in the co-rotating particle frame and the friction losses from the instantaneous friction losses of \cref{eq:erot}. All other forms collected here serve as consistency checks, as they are equivalent and exact for a closed cycle in dynamic equilibrium.

\subsection{Friction loss channel}\label{ssup:em}
The mechanical dissipation channel is attributed to surface friction. The instantaneous losses contributed by surface friction are given by
\begin{equation}
	P_{\text{rot}} = -\zeta_\text{r} \omega^2 + \boldsymbol{\omega} \cdot \boldsymbol{\Gamma}_\text{th}\;.
\end{equation}

Integrating the loss power over one field period $1/f$ gives the dissipated energy per cycle
\begin{equation}\label{eq:erot}
	E_{\text{rot}} = \int_{0}^{1/f} \Big(\zeta_\text{r} \omega^{2} - \boldsymbol{\omega}\cdot\boldsymbol{\Gamma}_{\text{th}}\Big) \text{d}t\;.
\end{equation}
At zero temperature, the second term vanishes, and the losses follow directly from the angular velocities of each particle and of the system as a whole. At finite temperature, the thermal torques must be recorded alongside the angular velocities, since the fluctuating contribution has to be subtracted to isolate the dissipated energy.

It is also possible to calculate the viscous friction losses from the magnetic fields.
Since $\bh{zee} = \bh{eff,0} - \bh{ani}$ for non-interacting particles with the Barnett field neglected, $E_\text{tot} - E_\text{mag}$ is the loop integral of the anisotropy field alone
\begin{equation}\label{eq:f_loss2}
	E_\text{rot} = \myu \ms \vm \oint_c \boldsymbol{m} \; \text{d}\bh{ani}\;.
\end{equation}
The anisotropy field is the loss channel through which energy leaves the moment towards the particle body, where it is dissipated by viscous friction with the carrier liquid. The loop integral therefore enters with the sign opposite to \cref{eq:m_loss}.
In the particle frame $\bh{ani} \cdot \bdv{m}$ is the rate of change of the anisotropy energy and integrates to zero over a cycle, so only the rotation of the axis contributes.
Neglecting inertia and the EdH torque of \cref{eq:lattice}, the reaction torque of the anisotropy coupling
\begin{equation}
    \boldsymbol{\Gamma}_\text{ani} = -\myu \ms \vm \bv{m} \times \bh{ani}
\end{equation}
is the only torque on the body besides the thermal one, so the mechanical balance
\begin{equation}
    \zeta_\text{r} \boldsymbol{\omega} = \boldsymbol{\Gamma}_\text{ani} + \boldsymbol{\Gamma}_\text{th}    
\end{equation}
turns \cref{eq:f_loss2} into the instantaneous friction losses
\begin{equation}\label{eq:f_loss3}
	E_\text{rot} = \oint_c \left( \zeta_\text{r} \, \omega^{2} - \boldsymbol{\omega} \cdot \boldsymbol{\Gamma}_\text{th} \right) \text{d}t \;.
\end{equation}
Immobile particles, for which $\boldsymbol{\omega} = 0$, give $E_\text{rot} = 0$ in both forms. The thermal torque is subtracted for the same reason that $\bh{th}$ is excluded from \cref{eq:m_loss}, as otherwise the rotational diffusion of the suspension is counted as a loss. The second method is used to calculate the losses in \cref{fig:PSP}.

\subsection{Combined losses}\label{ssup:et}
\begin{figure*}
	\centering
    \includegraphics[width=\textwidth]{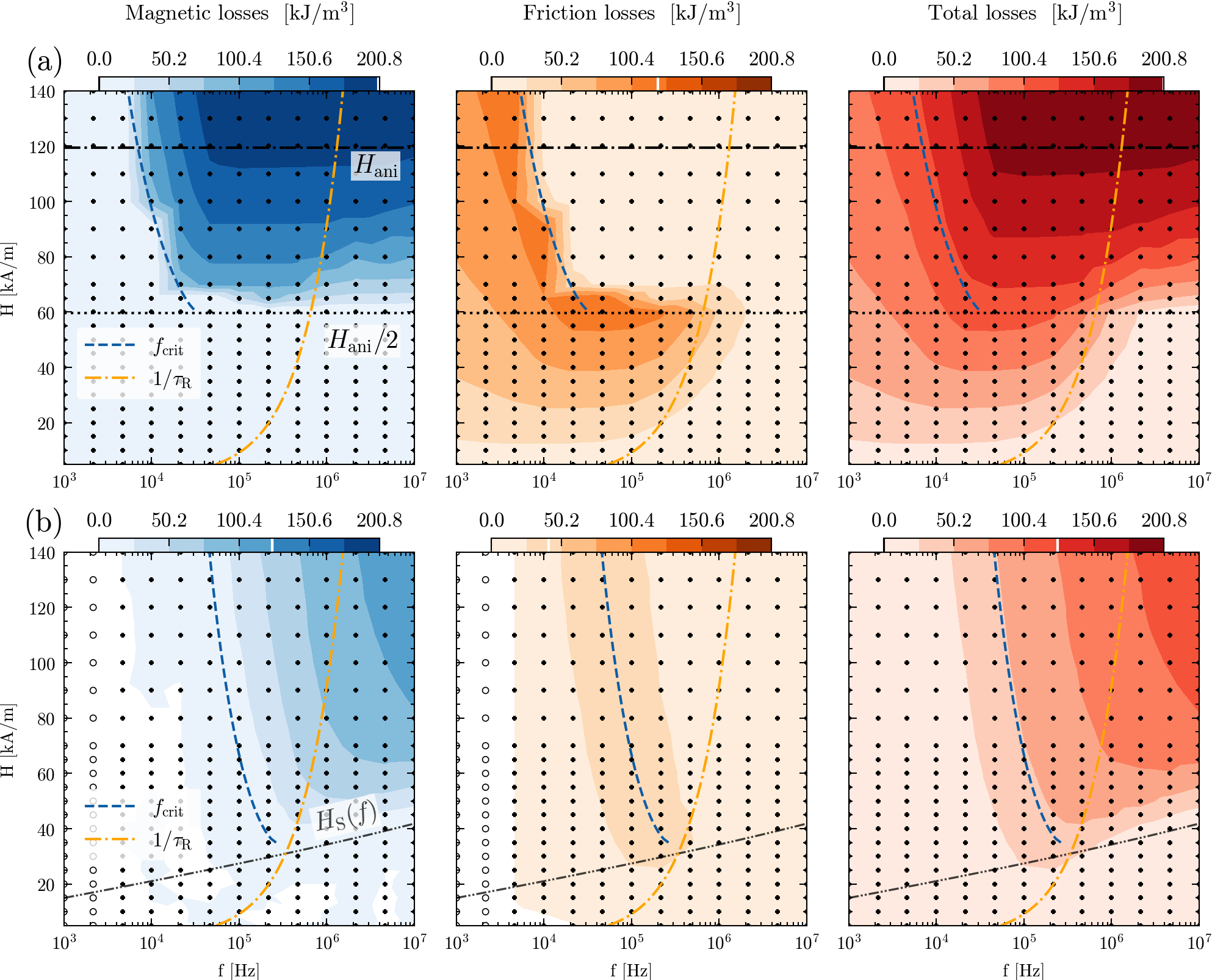}
	\caption[energy losses]{The average dissipated energy for 125 (or 64 for $f < \SI{10}{\kilo\hertz}$) non-interacting particles (a) for $T = \SI{0}{\kelvin}$ and (b) $T = \SI{310}{\kelvin}$, split into magnetic (left), viscous friction (center) and total (right), on a color scale shared between the two rows.
    The blue dashed line marks the critical frequency $f_\text{crit}$ of \cref{eq:fcrit}.
    The rotation limit (dash-dotted orange line) indicates the frequency above which the particle theoretically can no longer physically rotate in time to align with the field.
    The lines labeled $\h{ani}/2$ and $\h{ani}$ in (a) indicate the athermal switching field and the anisotropy field, while $\h{S}(f)$ in (b) is the switching field, lowered by thermal activation. Each marker represents a simulation with the specific field parameters. At $T = \SI{310}{\kelvin}$ and $f \leq \SI{2.15}{\kilo\hertz}$ only the total losses were computed and the magnetic and friction losses are left blank there (open markers).
	}
	\label{fig:PSP}
\end{figure*}

In conclusion, the dissipated power at zero temperature for a system in dynamic equilibrium, neglecting the Barnett field, which stays below \SI{3.5}{\ampere\per\meter} at the largest amplitude and rotation rate, can be written in various ways
\begin{align}
	P_\text{tot} &= -\myu \ms \vm \; \boldsymbol{m} \cdot \bdh{zee} & \label{eq:input_e} \\
	&= -\myu \ms \vm \; \boldsymbol{m} \cdot \bdh{eff,0} &+ & \myu \ms \vm \; \boldsymbol{m} \cdot \bdh{ani} \label{eq:sep_input_e} \\
	&= \myu \ms \vm \; \bh{eff,0} \cdot \bdv{m} &- & \myu \ms \vm \; \bh{ani} \cdot \bdv{m} \label{eq:parts_loss_e} \\
	&= \myu \ms \vm \; \bh{zee}' \cdot \bdv{m}' &+ & \zeta_\text{r} \; \omega^{2} \label{eq:ea_loss_e} \\
	&= \mathrlap{\frac{\alpha \ms \vm}{\gamma} ([\boldsymbol{\omega}_m-\boldsymbol{\omega}] \cross \boldsymbol{m})^{2} + \zeta_\text{r} \; \omega^{2} \;.} \label{eq:dur_loss}
\end{align}
\Cref{eq:input_e,eq:sep_input_e} refer to the energy that is put into the system and hold at every instant, whereas the remaining forms follow by partial integration and are equalities after integration over a closed cycle.
\Cref{eq:ea_loss_e} is the form used for the athermal results of \cref{fig:PSP}(a). 
\Cref{eq:dur_loss} calculates the instantaneous magnetic losses from the angular velocity of the magnetic moment following the derivation of Durhuus \textit{et al.} \cite{durhuus_conservation_2024}.

At finite temperature the same decomposition survives in the cycle and ensemble mean, with the thermal field excluded from the magnetic channel and the thermal torque subtracted from the friction channel
\begin{multline}\label{eq:mean_balance}
	\left\langle -\myu \ms \vm \; \boldsymbol{m} \cdot \bdh{zee} \right\rangle
	= \left\langle \myu \ms \vm \; \bh{zee}' \cdot \bdv{m}' \right\rangle \\
	+ \left\langle \zeta_\text{r} \, \omega^{2} - \boldsymbol{\omega} \cdot \boldsymbol{\Gamma}_\text{th} \right\rangle \;,
\end{multline}
which is the form used for the results at finite temperature.

Based on \cref{eq:etot,eq:emag,eq:erot}, the energy losses are calculated for different field strength and frequency values.
The total losses are the result of the motion of the magnetic moment in an applied magnetic field.
The magnetic losses are the result of the change in orientation of the magnetic moment relative to the lattice of the particle, while the friction losses are the result of the viscous friction between the particle and the surrounding carrier fluid.

\subsection{Comparison to previous results}\label{ssup:comp}
The results in this section use the parameter set of \cite{helbig_self-consistent_2023}, which differs slightly from that of the main text and allows a direct comparison with that previous work.
We take material parameters similar to magnetite: \textit{saturation magnetization} $\ms = \SI{400}{\kilo\ampere\per\meter}$, \textit{mass density} $\rho = \SI{5170}{\kilo\gram\per\cubic\meter}$ and \textit{uniaxial anisotropy constant} $\ku = \SI{30}{\kilo\joule\per\cubic\meter}$. The particle follows a simple core-shell model, with a \textit{magnetic core radius} $a_\text{m} = \SI{9}{\nano\meter}$ and a \textit{shell thickness} $h_s = \SI{1}{\nano\meter}$, which sets the hydrodynamic radius $a_\text{h} = \SI{10}{\nano\meter}$. For the \textit{Gilbert-damping parameter}, we choose $\alpha = 0.08$ and the carrier fluid is defined by the \textit{dynamic viscosity} $\eta = \SI{0.89}{\milli\pascal\second}$, which corresponds to the viscosity of water at \SI{25}{\celsius}.
Instead of one particle per simulation, the energy losses were averaged over all non-interacting particles. For the athermal simulations at low frequencies, only 64 particles were used to reduce computation time.

The only difference compared to the results in \cite{helbig_self-consistent_2023} occurs at low frequencies, where the new results show higher viscous losses. Due to the slow frequency, the particles can align with the field axis and as the field reverses the mechanical turn starts from a residual misalignment, which at zero temperature is set by numerical round-off. Thus, at frequencies $f < \SI{10}{\kilo\hertz}$, the athermal losses depend on the precision of the code and are not physically meaningful. Above \SI{10}{\kilo\hertz} the results agree to a median relative deviation of \SI{0.4}{\percent}, while below \SI{10}{\kilo\hertz} the deviation rises to a median of \SI{34}{\percent}.

\subsection{Energy losses with thermal fluctuations}
The influence of temperature on energy dissipation is highlighted in \cref{fig:PSP}. Each point in the figure corresponds to a simulation with 125 identical particles (or 64 for $f < \SI{10}{\kilo\hertz}$ because of the increased simulation time) for a given value pair of magnetic field strength and frequency of an alternating field.

At the lowest frequencies, the magnetic and friction losses could not be independently resolved, because the splitting of the magnetization and rotation updates introduces an error of first order in the time step (see \cref{M-sapp:vv} in the appendix of the main article) into the exchange between the two loss channels, which grows with the period. Therefore, only the total losses, which are not affected by this error, are computed, averaged over the converged cycles after the transient. We expect these losses to be dominated by viscous friction. For small amplitudes the split is also limited by statistical noise of about \SI{0.2}{\kilo\joule\per\cubic\meter}, which can make small magnetic losses negative.

For the given material parameters, the dimensionless energy barrier $\sigma \approx 21$ is very high, approximating a perfect rigid dipole. The Langevin parameter $\xi$ varies between 1.8 and 50, and the field flips the magnetization of a particle aligned with it when $\frac{\xi}{\sigma} = \frac{\myu H \ms}{\ku} > 2$.
Thermal influences on magnetic spin and mechanical motion lead to a reduction in overall hysteresis because of the reduced magnetization predicted by the Langevin equation in \cref{eq:lang} and the reduced switching field predicted by the modified Sharrock equation~\cite{pfeiffer_determination_1990,sharrock_time_1994}
\begin{equation}\label{eq:sharrock}
	\h{S} = x \h{ani} \left \{ 1 - \left [ \frac{1}{\sigma} \ln \left ( \frac{t}{\ln 2 \tau_\text{a}} \right ) \right ]^n \right \} \;,
\end{equation}
where $t$ is the time the field is applied, $\tau_\text{a}$ the attempt time, $x$ and $n$ are factors depending on the angle between the field and the easy axis $\phi$
\begin{align}\label{eq:nx}
	n &= \frac{1}{0.86 + 1.14 \; x(\phi)}\\
	x &= (\cos^\frac{2}{3}(\phi) + \sin^\frac{2}{3}(\phi))^{-\frac{3}{2}}\;.
\end{align}
Setting the temperature $T$ to zero produces a coercive field equal to the Stoner--Wohlfarth switching field.
The Stoner--Wohlfarth model of \cref{eq:sw} achieves the minimum coercive field at $\h{S}(\phi = \ang{45})$, which is exactly half the anisotropy field $\frac{\h{ani}}{2}$. 
At zero temperature, field-induced magnetic reversal cannot occur below that field strength.

\subsection{Dissipation regimes}

The energy dissipated by the two dominant relaxation processes can be separated to define the regimes of dissipation. The decomposition can be verified self-consistently against the total energy absorbed from the external field over one field period, $E_{\text{tot}} = E_{\text{mag}} + E_{\text{rot}}$, which agrees to \SI{0.02}{\percent} in the athermal case. At finite temperature, the residual is not proportional to the signal but forms an additive noise floor of \SI{0.5}{\kilo\joule\per\cubic\meter} per cycle (one standard deviation). Once switching is established, the decomposition reproduces the total work to within \SI{1}{\percent}, but at the onset the floor is comparable to $E_{\text{mag}}$ itself, and it stays a factor of two below the threshold of \SI{1}{\kilo\joule\per\cubic\meter} used to identify switching.

When the particle is driven by an external field, the competing time scale follows from balancing the Zeeman torque against the rotational viscous drag of a sphere $\zeta_\text{r}$ of \cref{M-eq:rfric}.
The instantaneous angular velocity is maximal at a lag angle of $\pi/2$, giving \cite{kawai_degenerate_2020}
\begin{equation}
    \omega_\text{c} = \myu\ms\vm H / (6 \eta V_\text{h})\;,
\end{equation}
with $V_\text{h}$ the hydrodynamic volume, and whose period
\begin{equation}\label{eq:visc_rot}
	\tau_\text{R} = \frac{2\pi}{\omega_\text{c}}
	              = \frac{12 \pi V_\text{h} \eta}{\myu\ms\vm H}
\end{equation}
sets the time required for the magnetic torque to rotate the particle against viscous drag~\cite{helbig_self-consistent_2023}. In a rotating field, $\tau_\text{R}$ is equivalently the field period below which the particle can no longer follow the field synchronously by mechanic rotation.
The transition from one regime to the other is sharp and well-defined in the athermal case.
However, the total losses do not show any noticeable change, having a continuous trend below \SI{2}{\mega\hertz}. This frequency lies above the rotational limit $1/\tau_\text{R}$.

Using the rotational friction coefficient $\zeta_\text{r} = 6 \eta V_\text{h}$, the Zeeman energy $E_\text{Zee} = \myu \ms \vm H$, and the Langevin parameter
\begin{equation}\label{eq:xi}
	\xi = \frac{E_\text{Zee}}{\kb T} = \frac{\myu \ms \vm H}{\kb T}\;,
\end{equation}
the time $\tau_\text{R}$ can be rewritten as
\begin{equation}
	 \tau_\text{R} = 2 \pi \frac{\zeta_\text{r}}{E_{\text{Zee}}} = 4 \pi \frac{\tau_\text{B}}{\xi}\;.
\end{equation}
Since $\tau_\text{R} \propto 1/H$ while $\tau_\text{B}$ is field independent, their ratio $\tau_\text{R}/\tau_\text{B} = 4 \pi / \xi$ measures the relative strength of magnetic driving and thermal reorientation. For $\xi \gg 4 \pi$ the field rotates the particle faster than it diffuses, while for $\xi \ll 4 \pi$ Brownian motion dominates the dynamics.

The dissipation regimes can be separated by a critical frequency and the coercive field strength. Above the critical values magnetic switching can occur. Because of the additional degree of freedom of rotation for the particles, the particles can generally rotate towards a favorable angle that facilitates the switching process. The angle of the lowest coercive field is $\phi = \ang{45}$ relative to the easy axis, which effectively halves the required field to switch the magnetization as predicted by the Stoner--Wohlfarth model in \cref{eq:sw} and the Sharrock equation in \cref{eq:sharrock}.
In previous studies \cite{carrey_simple_2011,helbig_self-consistent_2023} the critical threshold for athermal simulations was about $0.525 \h{ani}$ for alternating fields.

Typically in hyperthermia, a sinusoidal external magnetic field is applied to the nanoparticles. In this case, the criterion for reversing the direction of the magnetic moment depends not only on the field amplitude but also on the frequency of the applied field.
Below the critical frequency, the particle turns mechanically about \ang{180} every half cycle, carrying its moment with it, so that no barrier is crossed and only viscous losses appear. Above it, the turn is not completed and the moment reverses over the anisotropy barrier once per half cycle instead.
The turn is most exposed as the easy axis passes $\phi = \ang{45}$, with $\phi$ the angle between the easy axis and the field, where the astroid has its minimum. The viscous mode survives if the particle clears that orientation before the field reaches the switching field $\h{S}$. With $\tau$ the time in which the easy axis reorients, this gives 
\begin{equation}\label{eq:fcrit}
	f_\text{crit} = \frac{1}{2\pi\,\tau}\,\arcsin\!\left(\frac{\h{S}}{H_0}\right)\;.
\end{equation}
The expression is defined only for $H_0 > \h{S}$. Below the switching field, no reversal occurs at any frequency.
For the derivation of this frequency, see \cref{ssup:fcrit}.

At $T = 0$ the axis is driven by the field. The switching field is then that of the exposed orientation
\begin{equation}\label{eq:HS0}
	\h{S} = \h{ani}\,x(45^\circ) = \frac{\h{ani}}{2}\;,
\end{equation}
and $\tau$ is the time the driven turn needs to reach that orientation, which we take from the simulated trajectories at each amplitude.

\subsection{Critical switching frequency}\label{ssup:fcrit}
The critical frequency defines the onset of the magnetic losses. It is located by following the particle through a single half cycle and asking whether the easy axis clears the astroid minimum before the field reaches the switching field.
In the athermal case, the answer depends on the orientation the turn starts from.

The alignment torque is even in the field, so alignment survives a reversal and the axis is drawn to the field axis rather than to its direction. Each half cycle therefore begins with the particle almost antiparallel to the new field direction, at $\phi \simeq 0$ with the moment opposing it. Taking $t = 0$ at the zero crossing that starts the half cycle, the turn must reach the astroid minimum while the field is still below $\h{S}$ of \cref{eq:HS0}
\begin{equation}\label{eq:race}
	H_0\sin(2\pi f\,\tau) \le \h{S}\;
\end{equation}
and the first crossing, at $2\pi f\,\tau \le \pi/2$, gives \cref{eq:fcrit} when equal.

The turn starts from an unstable mechanical equilibrium. At $\phi \simeq 0$ the torque driving the turn vanishes linearly with the misalignment, so the axis turns away exponentially at a rate $1/\tau_\text{e}$ that follows the instantaneous field. Starting from the residual misalignment $\varepsilon$ left by the preceding half cycle, the astroid minimum is reached when
\begin{equation}\label{eq:log}
	\int_0^{\tau}\frac{\dd t}{\tau_\text{e}(t)} = \ln\!\left(\frac{45^\circ}{\varepsilon}\right)\;,
\end{equation}
so $\tau$ depends on $\varepsilon$ only logarithmically.
The misalignment $\varepsilon$ is not set by the model but by the numerical round-off of the integration, and we measure it to be of order $10^{-9}$ degrees.
At finite temperature, thermal fluctuations instead set the misalignment.

\Cref{eq:fcrit} assumes a quasi-static astroid and fails close to $H_0 = \h{S}$.
At $H_0/\h{S} = 1.005$ no reversal is observed below \SI{1.5}{\mega\hertz}, two orders of magnitude above the predicted boundary, and at $H_0/\h{S} = 1.09$ none is observed up to \SI{100}{\kilo\hertz}, the highest frequency swept at that amplitude. In both cases the field exceeds $\h{S}$ over too small a part of the cycle for the quasi-static description to hold.

The thermal fluctuations at non-zero temperatures usually prevent strong alignment of the easy axis with the field axis. In the thermal case the correlation time of the easy axis determines the critical frequency.
The correlation time of the $\ell$-th Legendre polynomial of the orientation is then $1/[\ell(\ell+1)D_r]$, with $D_r$ the rotational diffusion coefficient \cite{coffey_langevin_2003}. The moment is a vector and relaxes at $\ell = 1$.
The easy axis is a director, since the uniaxial energy depends on $(\boldsymbol{m}\cdot\boldsymbol{n})^2$ and therefore is symmetric in $\boldsymbol{n}$, so it relaxes at $\ell = 2$ and thus
\begin{equation}
    \tau = \tau_2 = \frac{1}{6D_r} = \frac{\tau_\text{B}}{3}\;,
    \qquad \tau_\text{B} = \frac{1}{2D_r} = \frac{3\eta V_\text{h}}{\kb T}\;.
\end{equation}
At finite temperature, $\h{S}$ is the amplitude at which a particle at orientation $\phi$ escapes over the barrier with probability $1/2$ within half a field period
\begin{equation}
    \int_0^{1/(2f)} \nu\bigl(\h{S} \sin(2\pi f t), \phi\bigr)\,\dd t = \ln 2\;,
\end{equation}
with the escape rate $\nu$ and the field dependence of the barrier of Ref.~\cite{pfeiffer_determination_1990}. Since rotational diffusion does not carry every particle through the Stoner--Wohlfarth minimum, $\phi$ is not fixed by the model. We fit a single switching field to the friction-loss maxima of the 12 amplitudes in \cref{fig:PSP}(b) through \cref{eq:fcrit} with $\tau = \tau_2$ fixed, and $\phi = \ang{70.6}$ is the orientation that reproduces it. Only $\h{S}$ is fitted.

\section{Videos}
Two videos are attached to this paper. Both show 125 particles simulated with the coupled \llg model at the parameters of the \SI{1.5}{\giga\hertz} hysteresis loop in \cref{M-ssec:loops}, $\lambda = 6$ and $H = 0.5\h{ani}$ in a periodic simulation box, visualized with \textit{ParaView}. The videos show the evolution of an initially agglomerated system under an applied field. The long video covers 15000 cycles over \SI{10}{\micro\second}, where the cluster falls apart. The short video shows the first 10 cycles of the same structure in more detail, highlighting the motion of the dipoles.
Additionally, the videos show on the right side the current and averaged hysteresis loop, $M_x/\ms$ against $H_x/H_0$ (top), and the fraction of particles in the largest cluster (bottom), where a cluster is defined as two particles that are closer than 1.3 contact distances and their dipolar energy is negative.
The particles are represented as low-polygon spheres, where their polar axis represents the easy axis and their color indicates the alignment of their dipole moment, also shown as an arrow, with the field in x-axis.

\bibliography{references}